\documentclass[aps,physrev,preprint,groupedaddress]{revtex4-2}

\usepackage{graphicx}
\usepackage{dcolumn}
\usepackage{bm} 
\usepackage[unicode=true,colorlinks=true,linkcolor=magenta, urlcolor=blue, citecolor = blue,breaklinks]{hyperref}
\usepackage{tikz-feynman}
\usepackage{amsmath}
\usepackage{comment}
\usepackage{natbib}

\newcommand{\bra}[1]{\mathop{\langle{#1}\left.\hspace{-3 pt}\right|}\nolimits}
\newcommand{\ket}[1]{\mathop{\left|\hspace{-4 pt}\right.{#1}\hspace{-1 pt}\rangle}\nolimits}

\def\Bmmne {B^-\rightarrow \mu^+ \mu^- e^- \bar{\nu}_{e}}
\def\Bmmmn {B^-\rightarrow \mu^+ \mu^- \mu^- \bar{\nu}_{\mu}}
\def\Beemn {B^-\rightarrow e^+ e^- \mu^- \bar{\nu}_{\mu}}
\def\Beeen {B^-\rightarrow e^+ e^- e^- \bar{\nu}_{e}}
\def\Bllin {B^-\rightarrow \ell^+ \ell^- \ell'^- \bar{\nu}_{\ell'}}
\def\Bllln {B^-\rightarrow \ell^+ \ell^- \ell^- \bar{\nu}_{\ell}}
\def\M  {{\cal M}}
\def\w {\mbox{\footnotesize ${\cal W}$}}

\def\addressFIAN{P.N. Lebedev Physical Institute of the Russian Academy of Sciences, Moscow, Russia}
\def\addressMSU{Faculty of Physics, Lomonosov Moscow State University, Moscow, 119234 Russia}
\def\addressSINP{Skobeltsyn Institute of Nuclear Physics, Lomonosov Moscow State University, Moscow, 119234 Russia}

\def\addressMIPT{Moscow Institute of Physics and Technology, Moscow, 141701 Russia}

\begin{document}


\title{Rare decays of charged $B$ mesons to three charged leptons and a neutrino in the method of Orthogonal Amplitudes}

\author{\firstname{A.G.}~\surname{Bagdatova}}
\email[E-mail: ]{bagdatovaag@lebedev.ru }
\affiliation{\addressFIAN}
\author{\firstname{S.P.}~\surname{Baranov}}
\affiliation{\addressFIAN} \affiliation{\addressSINP}
\author{\firstname{N.V.}~\surname{Nikitin}}
\affiliation{\addressFIAN} \affiliation{\addressSINP} \affiliation{\addressMSU} \affiliation{\addressMIPT}
\author{\firstname{D.S.}~\surname{Ostapovich}}
\email[E-mail: ]{d.ostapovich@lebedev.ru }
\affiliation{\addressFIAN} \affiliation{\addressMSU}




\date{\today}

\begin{abstract}
    We revisit the decays $B^- \to \ell^+ \ell^- \bar{\nu}_{\ell'} \ell'^-$ in both $\ell \neq \ell'$ and $\ell = \ell'$ cases. Non-zero lepton masses and interference terms are fully taken into account in both cases. Excited resonances are included with revised relative phases. The calculations are performed using the method of Orthogonal Amplitudes. In the identical lepton case, the interference is positive and contributes about 1\% of the branching ratio. We calculate branching fractions, and single and double differential distributions using two form factor sets obtained in different quark models. For $B^- \to \mu^+ \mu^- \bar{\nu}_{\mu} \mu^-$, the dispersion and quasipotential approaches give branching fractions of $4.01\times10^{-8}$ and $3.02\times10^{-8}$, respectively.
\end{abstract}


\maketitle

\section{Introduction}

In this paper, we revisit theoretical predictions originally obtained in~\cite{danilina2018four,danilina2020decays} for processes of types $\Bllin$ and $\Bllln$. The ongoing experimental research~\cite{aaij2019search} requires accurate and comprehensive theoretical predictions. The current upper limit on the branching ratio
\begin{equation}
\mathrm{Br}(B^- \rightarrow \mu^+ \mu^- \mu^- \bar{\nu}_{\mu}) < 0.16 \times 10^{-7}
\end{equation}
is considerably lower than most of the corresponding theoretical estimates~\cite{danilina2020decays, beneke2021qcd, bharucha2021probingstructurebmeson, wang2022qcd, kurten2023dispersion, ivanov2022analysis, ivanov2022ident, ivanov2022erratum, Bagdatova2025} displayed in Table~\ref{tab:previous_results}.

\begin{table}[htbp!]
\caption{\label{tab:previous_results} Previous theoretical estimates of branching ratios for the decays $\Bllin$ and $\Bllln$.}
\begin{ruledtabular}
\begin{tabular}{c|c|c|c|c}
& $\Bmmne$ & $\Beemn$ & $\Bmmmn$ & $\Beeen$ \\
\hline
\cite{danilina2020decays}	&  $0.6 \times 10^{-7}$  	& $0.8 \times 10^{-7}$  &  $0.7 \times 10^{-7}$     &\\
\cite{beneke2021qcd}   	&  $1.78 \times 10^{-8}$	& $2.48 \times 10^{-8}$ &  $1.77 \times 10^{-8}$	& $2.57 \times 10^{-8}$\\
\cite{bharucha2021probingstructurebmeson} 	&  $5.19 \times 10^{-8}$	& $7.59 \times 10^{-8}$ &  $6.02 \times 10^{-8}$	& $6.02 \times 10^{-8}$\\
\cite{wang2022qcd}     	      &  $1.23 \times 10^{-9}$  & & &\\
\cite{kurten2023dispersion}   &  $3.19 \times 10^{-8}$	& $3.78 \times 10^{-8}$ & &\\
\cite{ivanov2022analysis,ivanov2022ident, ivanov2022erratum}     &  $3.01 \times 10^{-8}$	& $5.19 \times 10^{-8}$ &  $3.02 \times 10^{-8}$	&\\ 
\cite{Bagdatova2025}     &  $3.7 \times 10^{-8}$	& $3.9 \times 10^{-8}$ & &\\ 
\end{tabular}
\end{ruledtabular}
\end{table}

In our previous work~\cite{Bagdatova2025}, a number of new effects were taken into consideration, compared to our earlier analyses~\cite{danilina2018four,danilina2020decays}. First, non-zero lepton masses were fully included in the calculation allowing for the use of the precise formula for the bremsstrahlung amplitude. Second, the form factors were modified with a subtraction procedure~\cite{danilina2024rare} in order to maintain the gauge invariance. Third, the excited vector resonances $\rho^0(1450)$, $\rho^0(1700)$, $\omega(1420)$, $\omega(1650)$ were included in addition to the light resonances $\rho^0(770)$ and $\omega(782)$. However, only the case of non-identical leptons in the final state was considered.

In the present work, we improve the calculations further by taking the following contributions and effects into account. 
\begin{enumerate}
    \item Relative phases of the excited vector resonances with respect to the light ones were revised.
    \item The method of Orthogonal Amplitudes is applied to the case of identical leptons in the final state. This allows for the precise calculation of the interference term between the direct and exchange amplitudes, which was approximated in all earlier studies.
    \item The difference between the results obtained using different models for the form factors is investigated. The dispersion approach (D-RQM)~\cite{melikhov2000weak} and the quasi-potential approach (QP-RQM)~\cite{faustov2022relativistic,galkin2026exclusive} to the relativistic quark model are used for this purpose.
\end{enumerate}

The article is organized as follows. In Section I we introduce the topic and previously obtained results. In Section II, we define the effective Hamiltonian, hadronic matrix elements and kinematic variables. In Section III, we present the theoretical framework for calculating decay amplitudes. In Section IV, we provide an overview of the method of Orthogonal Amplitudes used in our calculations. In Section V, we present the numerical results and discuss the impact of various contributions. Finally, in Section VI, we summarize our findings and provide concluding remarks.

\section{Effective Hamiltonians and hadronic matrix elements definitions}
First, we define the effective Hamiltonian of the $B^- (p) \rightarrow \gamma^*\,(q)\,\,W^-\,(k) \rightarrow \ell^+\,(k_1)\,\ell^- (k_2) \bar{\nu}_{\ell'} (k_3) \ell'^- (k_4)$ decay. It takes the following form:
\begin{equation} \label{eq:Hamiltonian}
\mathcal{H}_{\text{eff}} (x) = \mathcal{H}_W (x) + \mathcal{H}_{\text{em}} (x). 
\end{equation}

Here, the weak Hamiltonian for the $b \rightarrow uW^- \rightarrow u\ell^- \bar{\nu_{\ell}}$ transition is written as
\begin{equation} \label{eq:WeakHamiltonian}
\mathcal{H}_W (x) = -\frac{G_F}{\sqrt{2}} V_{ub} (\bar{u}(x) \gamma^\mu (1-\gamma^5) b(x)) (\bar{\ell} \gamma_\mu (1-\gamma^5)\nu_\ell (x)) + h.c.,
\end{equation}
where $u(x), b(x)$ are quark fields, $\ell(x), \nu_\ell (x)$ are leptonic fields, $G_F$ is the Fermi constant, $V_{ub}$ is the corresponding Cabibbo-Kobayashi-Maskawa (CKM) matrix element. The $\gamma^5$ matrix is defined as $\gamma^5 = \gamma_5 = i \gamma^0 \gamma^1 \gamma^2 \gamma^3$.

Then, the electromagnetic Hamiltonian has the form
\begin{equation} \label{eq:EMHamiltonian}
\mathcal{H}_{\text{em}}(x) = -e \sum_{f} Q_f \left( \bar{f}(x) \gamma^\mu f(x) \right) A_\mu(x) = -j^{\mu}_{\text{em}}(x) A_\mu(x),
\end{equation}
where the elementary charge $e = |e| > 0$ is normalized by $e^2 = 4\pi \alpha_{\text{em}}$, $\alpha_{\text{em}} \approx 1/137$ is the fine structure constant, $Q_f$ is the electric charge of the fermion $f$ in units of elementary charge, $f(x)$ is the fermionic field of flavor $f$, and $A_\mu(x)$ is the four-potential of the electromagnetic field.


Second, throughout this paper, we use dimensionless invariant masses $x_{ij} = \frac{(k_i + k_j)^2}{M_B^2}$ and 
$x_{ijm} = \frac{(k_i + k_j + k_m)^2}{M_B^2}$, where $M_B$ is the mass of the $B^{-}$ meson, $k_{i}$ are lepton four-momenta. Combined four-momenta are denoted as $q = k_1 + k_2$, $k = k_3 + k_4$,
$\tilde{q} = k_1 + k_4$ and $\tilde{k} = k_2 + k_3$. The $B^-$ meson four-momentum is $p = q + k = \tilde{q} + \tilde{k}$. 

\begin{figure}[htbp!]
\centerline{\includegraphics{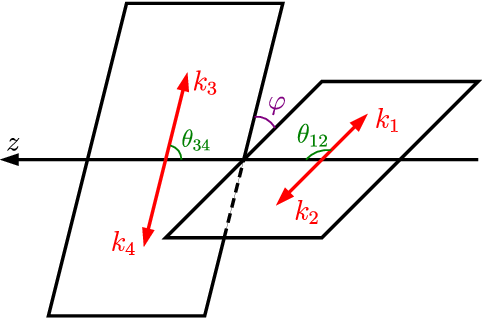}} 
\caption{
The $B^-(p) \rightarrow \ell^+(k_1) \ell^-(k_2) \bar{\nu}_{\ell'}(k_3) \ell'^-(k_4)$ decays' kinematics in the lepton-pair rest frame.
} \label{fig:Kinemat_Picture}
\end{figure}

Furthermore, we define $\theta_{12}$ as the angle between the momenta of the lepton $\ell^+$ and the $B^-$ meson in the rest frame of the lepton pair $\ell^+ \ell^-$; and $\theta_{34}$ as the angle between the momenta of the neutrino $\bar{\nu}_{\ell'}$ and the $B^-$ meson in the rest frame of the lepton pair $\bar{\nu}_{\ell'} \ell'^-$, as shown in Figure~\ref{fig:Kinemat_Picture}. Consequently, $y_{12} = \cos \theta_{12}$ and $y_{34} = \cos \theta_{34}$. The other angular variables are defined in the $B^-$ meson rest frame: $\alpha_{ij}$ are the angles between the momenta $\mathbf{k}_i$ and $\mathbf{k}_j$; $\varphi_{12,4}$ is the angle between the vector $\mathbf{a}_{12} = \left[\mathbf{k}_1 \times \mathbf{k}_2\right]$ and the momentum $\mathbf{k}_4$; $\varphi_{1,24}$ is the angle between the momentum $\mathbf{k}_1$ and the vector $\mathbf{a}_{24} = \left[\mathbf{k}_2 \times \mathbf{k}_4\right]$; $\varphi_{12,34}$ is the angle between vectors $\mathbf{a}_{12}$ and $\mathbf{a}_{34} = \left[\mathbf{k}_4 \times \mathbf{k}_3\right]$ which corresponds to the azimutal angle $\varphi$ defined in Figure~\ref{fig:Kinemat_Picture} and in Ref.~\cite{danilina2020decays}. Note that the kinematic equation for $\cos \varphi$ (B3) in Ref.~\cite{danilina2020decays} contains a misprint, which was corrected in the present work. The corrected equation is as follows:
\begin{equation}
    -2 \sqrt{x_{12} x_{34} (1 - y_{12}^2) (1 - y_{34}^2)} \cos \varphi + (1 -x_{12} - x_{34}) y_{12} y_{34} = x_{13} - x_{14} - x_{23} + x_{24}.
\end{equation}

Lastly, let us define the hadronic matrix elements:
\begin{equation} \label{eq:HadronicME} \begin{aligned} 
\bra{0} \bar{u} \gamma^\mu \gamma^5 b \ket{B^- (M_B, p)} &= i f_{B} p^\mu,\\
\bra{0} \bar{q} \gamma^\mu Q \ket{V (M_V, q, \epsilon)} &= \epsilon^\mu M_V f_V,\\
\bra{V (M_V, q, \epsilon)} \bar{u} \gamma_\mu b \ket{B^- (M_B, p)} &= \frac{2 V^{(V)}(k^2)}{M_B + M_V} \varepsilon_{\mu\nu\alpha\beta} \epsilon^{*\nu} p^\alpha q^\beta,\\
\bra{V (M_V, q, \epsilon)} \bar{u} \gamma_\mu \gamma^5 b \ket{B^- (M_B, p)} = i \epsilon^{*\nu} &\left[ (M_B + M_V) A_1^{(V)}(k^2) g_{\mu\nu} - \frac{A_2^{(V)}(k^2)}{M_B + M_V} (p + q)_\mu p_\nu \right. \\
  &- \left. \frac{2 M_V}{k^2} (A_3^{(V)}(k^2) - A_0^{(V)}(k^2)) k_\mu p_\nu \right], \\
\bra{B^* (M_{B^*}, k, \epsilon)} \bar{b} \gamma_\mu b \ket{B^- (M_B, p)} &=  \frac{2 V_b (q^2)}{M_B + M_{B^*}} \varepsilon_{\mu\nu\alpha\beta} \epsilon^{*\nu} p^\alpha k^\beta,
\end{aligned} \end{equation}
where $f_V$ is the leptonic decay constant of a vector meson $V$, $M_V$ is its mass, the $B^{*-}$ meson mass is denoted as $M_{B^*}$
and $\epsilon^\mu$ is the polarization vector of either $V$ or $B^{*-}$. The form factors $V^{(V)}$ and $A_i^{(V)}$ are
defined according to the papers \cite{melikhov2000weak, faustov2022relativistic,galkin2026exclusive}, including the form factor
\begin{equation*}
A_3^{(V)}(k^2) = \frac{1}{2}\left[A_1^{(V)}(k^2)+A_2^{(V)}(k^2)\right] + \frac{M_B}{2M_V} \left[A_1^{(V)}(k^2)-A_2^{(V)}(k^2)\right].
\end{equation*}
The fully antisymmetric Levi-Civita tensor $\varepsilon^{\mu \nu \alpha \beta}$ components are determined by $\varepsilon^{0123} = -1$. 
In the Minkowski spacetime, the metric is defined as $g_{\mu \nu} = \text{diag}(1, -1, -1, -1)$.

\section{Calculation of the four-leptonic decay amplitudes}

\begin{figure}[htbp!]
\begin{tikzpicture}
\begin{feynman}
\vertex (bin);
\vertex[below=0.6cm of bin] (din);
\vertex at ($(bin)!0.5!(din) + (-0.8cm, 0)$) (Blabel) {\(B^{-} (p)\)};
\vertex at ($(bin) + (0.2cm, -0.2cm)$) (bint);
\vertex at ($(din) + (0.2cm, 0.2cm)$) (dint);
\vertex[right=1.5cm of bint] (bblob);
\vertex[right=1.5cm of dint] (dblob);
\vertex at ($(bblob)!0.5!(dblob)$) (blob);
\vertex[right=1.5cm of blob] (wint);
\vertex at ($(wint) + 1.5*(3cm, 0.5cm)$) (lprime) {\(\ell'^{-} (k_4)\)};
\vertex at ($(wint)!0.3!(lprime)$) (gint);
\vertex[above=2cm of gint] (gout);
\vertex at ($(wint) + 1.5*(3cm, -1cm)$) (nuprime) {\(\bar{\nu}_{\ell'} (k_3)\)};
\vertex at ($(gout) + (2cm, 1cm)$) (lplus) {\(\ell^{+} (k_1)\)};
\vertex at ($(gout) + (2cm, -0.5cm)$) (lminus) {\(\ell^{-} (k_2)\)};

\diagram* {
(bin) -- (bint) -- (dint) -- (din),
(bint) -- (bblob) -- (dblob) -- (dint),
(blob) -- [scalar, edge label = \(W^{-} (p)\)] (wint),
(nuprime) -- [fermion] (wint) -- [fermion] (gint) -- [fermion] (lprime),
(gint) -- [boson, edge label =  \(\gamma^{*} (q)\)] (gout),
(lplus) -- [fermion] (gout) -- [fermion] (lminus),
};

\draw (blob) node[circle,fill = black,scale=0.6];
\end{feynman}
\end{tikzpicture} 

\caption{Diagram for virtual photon emission via bremsstrahlung} \label{fig:FeynDiag_brem}
\end{figure}
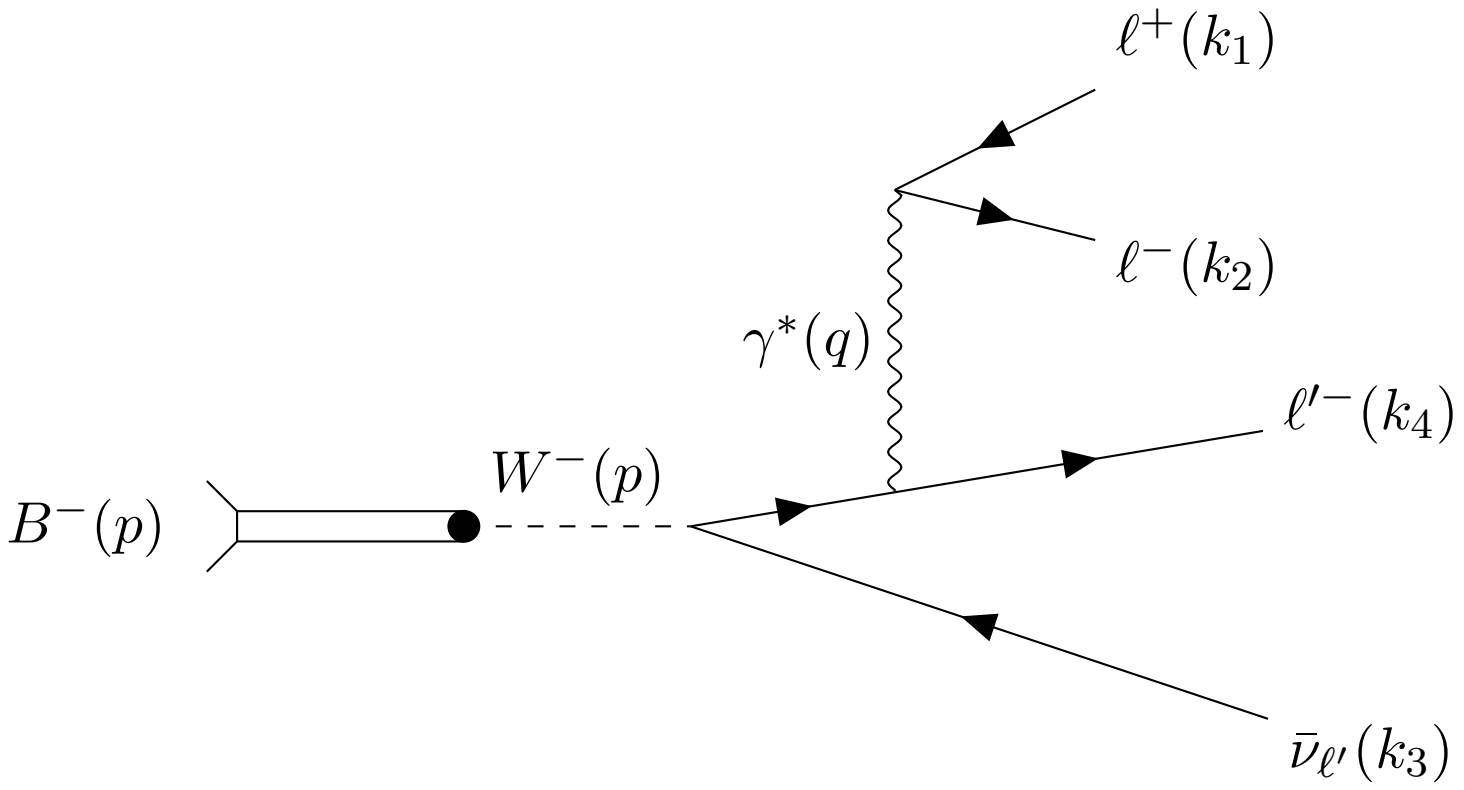

The main contributions to the amplitude of the decay $B^- (p) \rightarrow \ell^+ (k_1) \ell^- (k_2) \bar{\nu}_{\ell'} (k_3) \ell'^- (k_4)$ in the case where $\ell \neq \ell'$ are the virtual photon emission by a $u$-quark, the virtual photon emission by a $b$-quark, and bremsstrahlung (the photon emission by a lepton in the final state). The corresponding Feynman diagrams are shown in Figures~\ref{fig:FeynDiag_u},~\ref{fig:FeynDiag_b}, and~\ref{fig:FeynDiag_brem}. The total amplitude can be written as a sum of these three contributions (index (NI) denotes the case where the final-state leptons are not identical):
\begin{equation} \label{eq:TotalAmplitude}
\mathcal{M}^{\text{(NI)}}\left(k_1, k_2, k_3, k_4\right) = \mathcal{M}^{(u)} + \mathcal{M}^{(b)} + \mathcal{M}^{(\text{brem})}. 
\end{equation}

\begin{figure}[htbp!]
\begin{tikzpicture}
\begin{feynman}
\vertex (bin);
\vertex[below=0.6cm of bin] (din);
\vertex at ($(bin)!0.5!(din) + (-0.8cm, 0)$) (Blabel) {\(B^{-} (p)\)};
\vertex at ($(bin) + (0.2cm, -0.2cm)$) (bint);
\vertex at ($(din) + (0.2cm, 0.2cm)$) (dint);
\vertex[right=1.5cm of bint] (bblob);
\vertex[right=1.5cm of dint] (dblob);
\vertex at ($(bblob)!0.5!(dblob)$) (blob);
\vertex[right=2cm of blob] (blob2);
\vertex at ($(blob)!0.5!(blob2) + (0, 1.25cm)$) (wint);
\vertex[above=1.5cm of wint] (wout);
\vertex[above=0.1cm of blob2] (vin1);
\vertex[below=0.1cm of blob2] (vin2);
\vertex[right=1.5cm of vin1] (vout1);
\vertex[right=1.5cm of vin2] (vout2);
\vertex at ($(vout1)!0.5!(vout2)$) (gint);
\vertex[right=1.5cm of gint] (gout);
\vertex at ($(wout) + (2cm, 1cm)$) (lprime) {\(\ell'^{-} (k_4)\)};
\vertex at ($(wout) + (2cm, -1cm)$) (nuprime) {\(\bar{\nu}_{\ell'} (k_3)\)};
\vertex at ($(gout) + (2cm, 1cm)$) (lplus) {\(\ell^{+} (k_1)\)};
\vertex at ($(gout) + (2cm, -1cm)$) (lminus) {\(\ell^{-} (k_2)\)};

\diagram* {
(bin) -- (bint) -- (dint) -- (din),
(bint) -- (bblob) -- (dblob) -- (dint),
(blob) -- [fermion, edge label = \(b\)] (wint) -- [fermion, edge label = \(u\)] (blob2) -- [fermion, edge label = \(u\)] (blob),
(wint) -- [scalar, edge label = \(W^{-} (k)\)] (wout),
(gint) -- [boson, edge label = \(\gamma^{*} (q)\)] (gout),
(nuprime) -- [fermion] (wout) -- [fermion] (lprime),
(lplus) -- [fermion] (gout) -- [fermion] (lminus),
(vin1) -- (vout1) -- (vout2) -- [edge label = \( V(q)\)] (vin2),
};

\draw (blob) node[circle,fill = black,scale=0.6];
\draw (blob2) node[circle,fill = black,scale=0.6];
\draw (gint) node[circle,fill = black,scale=0.6];
\end{feynman}
\end{tikzpicture}

\caption{Diagram for virtual photon emission by a u-quark} \label{fig:FeynDiag_u}
\end{figure}
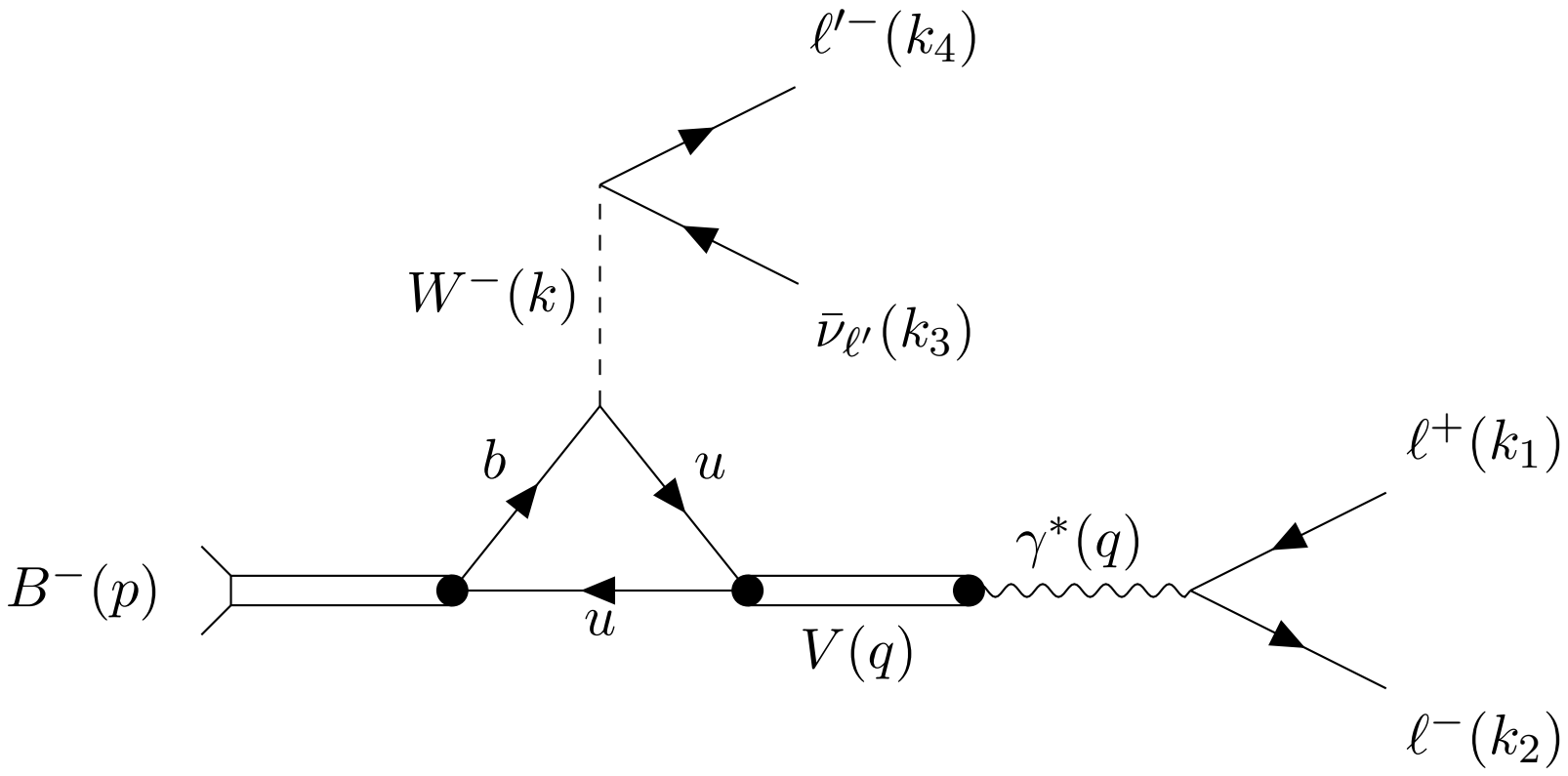

\begin{figure}[htbp!]
\begin{tikzpicture}
\begin{feynman}
\vertex (bin);
\vertex[below=0.6cm of bin] (din);
\vertex at ($(bin)!0.5!(din) + (-0.8cm, 0)$) (Blabel) {\(B^{-} (p)\)};
\vertex at ($(bin) + (0.2cm, -0.2cm)$) (bint);
\vertex at ($(din) + (0.2cm, 0.2cm)$) (dint);
\vertex[right=1.5cm of bint] (bblob);
\vertex[right=1.5cm of dint] (dblob);
\vertex at ($(bblob)!0.5!(dblob)$) (blob);
\vertex[right=2cm of blob] (blob2);
\vertex at ($(blob)!0.5!(blob2) + (0, 1.25cm)$) (wint);
\vertex[above=1.5cm of wint] (wout);
\vertex[above=0.1cm of blob2] (vin1);
\vertex[below=0.1cm of blob2] (vin2);
\vertex[right=1.5cm of vin1] (vout1);
\vertex[right=1.5cm of vin2] (vout2);
\vertex at ($(vout1)!0.5!(vout2)$) (gint);
\vertex[right=1.5cm of gint] (gout);
\vertex at ($(wout) + (2cm, 1cm)$) (lprime) {\(\ell^{-} (k_2)\)};
\vertex at ($(wout) + (2cm, -1cm)$) (nuprime) {\(\ell^{+} (k_1)\)};
\vertex at ($(gout) + (2cm, 1cm)$) (lplus) {\(\bar{\nu}_{\ell'} (k_3)\)};
\vertex at ($(gout) + (2cm, -1cm)$) (lminus) {\(\ell'^{-} (k_4)\)};

\diagram* {
(bin) -- (bint) -- (dint) -- (din),
(bint) -- (bblob) -- (dblob) -- (dint),
(blob) -- [fermion, edge label = \(b\)] (wint) -- [fermion, edge label = \(b\)] (blob2) -- [fermion, edge label = \(u\)] (blob),
(wint) -- [boson, edge label = \(\gamma^{*} (q)\)] (wout),
(gint) -- [scalar, edge label = \(W^{-} (k)\)] (gout),
(nuprime) -- [fermion] (wout) -- [fermion] (lprime),
(lplus) -- [fermion] (gout) -- [fermion] (lminus),
(vin1) -- (vout1) -- (vout2) -- [edge label = \( B^{*}(k)\)] (vin2),
};

\draw (blob) node[circle,fill = black,scale=0.6];
\draw (blob2) node[circle,fill = black,scale=0.6];
\draw (gint) node[circle,fill = black,scale=0.6];
\end{feynman}
\end{tikzpicture}

\caption{Diagram for virtual photon emission by a b-quark} \label{fig:FeynDiag_b}
\end{figure}
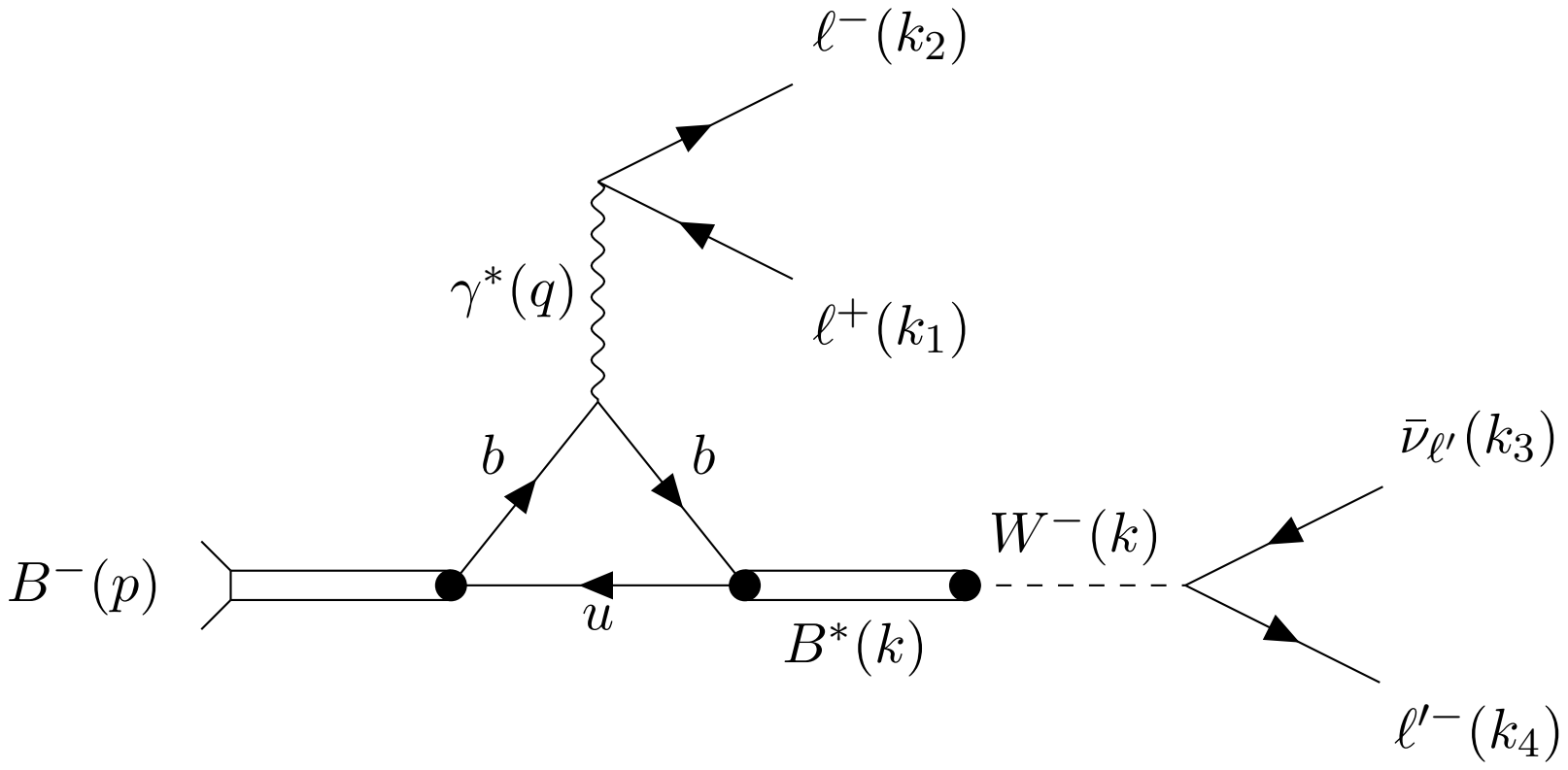

The amplitude of the diagram in Fig.~\ref{fig:FeynDiag_u} was calculated within the framework of the vector meson dominance (VMD) model, following Refs.~\cite{danilina2020decays, danilina2024rare, Bagdatova2025}. The sum over the contributions of the light $\rho^0(770)$, $\omega(782)$ and excited $\rho^0(1450)$, $\rho^0(1700)$, $\omega(1420)$, $\omega(1650)$ vector resonances (denoted as $V$) yields the following expression for the amplitude:
\begin{equation} \begin{aligned} \label{eq:amplitude_VMD_raw}
\mathcal{M}^{(u)} &= \frac{\mathcal{A}}{q^2} \sum_{V} \bra{0} \bar{u}  \gamma_\nu u \ket{V(q)} \frac{1}{q^2 - M_V^2 + i \Gamma_V M_V} \\
&\times \bra{V(q)} \bar{u} \gamma_\mu (1-\gamma^5) b \ket{B^-(p)} j^\nu(k_2, k_1) J^\mu(k_4, k_3),
\end{aligned} \end{equation}
where $\mathcal{A} = -i\frac{G_F}{\sqrt{2}} 4\pi \alpha_{\text{em}} V_{ub}$. Lepton currents are defined as
\begin{equation} \label{eq:lepton_currents}
j^\nu (k_2, k_1) =  \bar{\ell}(k_2) \gamma^\nu \ell (-k_1) \quad \text{and} \quad J^\mu(k_4, k_3) = \bar{\ell'}(k_4) \gamma^\mu (1 - \gamma^5) \nu_{\ell'} (-k_3).
\end{equation}
Note that the contributions from $\rho^0(1450)$ and $\omega(1420)$ resonances have a negative relative phase with respect to the light $\rho^0(770)$ and $\omega(782)$ resonances, while the contributions from $\rho^0(1700)$ and $\omega(1650)$ resonances have a positive relative phase. These phases are determined by the radial wave function of the corresponding resonance.

Using the hadronic matrix elements defined in (\ref{eq:HadronicME}), we arrive at the following formula for the amplitude:
\begin{equation} \label{eq:amplitude_VMD}
\mathcal{M}^{(u)} = \frac{\mathcal{A}}{q^2} \sum_{V} \frac{I_V M_V f_V}{q^2 - M_V^2 + i \Gamma_V M_V} \mathcal{F}^{(V)}_{\mu \nu} j^\nu(k_2, k_1) J^\mu(k_4, k_3),
\end{equation}
where $I_V = \bra{\bar{u}u}V\rangle$ is an isospin factor and tensor $\mathcal{F}^{(V)}_{\mu \nu}$ is a combination of form factors:
\begin{equation} \label{eq:F_structure_VMD} \begin{aligned}
\mathcal{F}^{(V)}_{\mu\nu} &= \frac{2 V^{(V)}(k^2)}{M_B + M_V} \varepsilon_{\mu\nu k q} - i \left[ (M_B + M_V) A_1^{(V)}(k^2) g_{\mu\nu} \right. \\
&\left. -\, \frac{A_2^{(V)}(k^2)}{M_B + M_V} (k + 2q)_\mu k_\nu - \frac{2 M_V}{k^2} (A_3^{(V)}(k^2) - A_0^{(V)}(k^2)) k_\mu k_\nu \right].
\end{aligned} \end{equation}
For simplification of calculations, we rewrite the expression (\ref{eq:amplitude_VMD}) in a more convenient form:
\begin{equation} \label{eq:amplitude_VMD_funcs} \begin{aligned}
\mathcal{M}^{(u)} &= \frac{\mathcal{A}}{q^2} j^\nu(k_2, k_1) J^\mu(k_4, k_3) \times \left[ \frac{a'(x_{12}, x_{34})}{M_B} \varepsilon_{\mu\nu k q} \right. \\
& \left. - i M_B b'(x_{12}, x_{34}) g_{\mu\nu} - 2i \frac{d'(x_{12}, x_{34}) k_\mu - c'(x_{12}, x_{34}) q_\mu}{M_B} k_\nu \right],
\end{aligned} \end{equation}
where the dimensionless functions $a'(x_{12}, x_{34})\,\ldots\,d'(x_{12}, x_{34})$ are linear combinations of form factors.

As shown in Ref.~\cite{ivanov2022analysis}, the amplitude in the form (\ref{eq:amplitude_VMD}) violates gauge invariance. To preserve it, a subtraction procedure must be applied to the dimensionless functions $a'(x_{12}, x_{34})\,\ldots\,d'(x_{12}, x_{34})$. There are several ways to perform it. Following the algorithm proposed in Ref.~\cite{danilina2024rare}, the amplitude of virtual photon emission by a $u$-quark can be represented as follows:
\begin{equation}
\mathcal{M}^{(u)} = \frac{\mathcal{A}}{q^2} T_{\mu \nu} j^\nu(k_2, k_1) J^\mu(k_4, k_3),
\end{equation}
where the tensor $T_{\mu \nu}$ is a sum of two terms: a transverse $T^\perp_{\mu \nu}$, which satisfies the condition $T^\perp_{\mu \nu} q^\nu = 0$, and a longitudinal $T^\parallel_{\mu \nu}$. This tensor can be represented in the most general form:
\begin{equation} \begin{aligned}
T_{\mu \nu} &= \varepsilon_{\mu\nu k q} \frac{a'(x_{12}, x_{34})}{M_B} - i \left( g_{\mu\nu} - \frac{q_\nu q_\mu}{q^2} \right) M_B b'(x_{12}, x_{34})\\
&-i\left(k_\nu - \frac{(qk)}{q^2}q_\nu\right)\left(k_\mu \frac{2d'(x_{12}, x_{34})}{M_B} - q_\mu \frac{2c'(x_{12}, x_{34})}{M_B}\right) - iQ_B f_B \frac{q_\nu p_\mu}{q^2},
\end{aligned} \end{equation}
where $Q_B$ is the charge of the $B$-meson and $f_B$ is its lepton decay constant. It can be shown that the functions $a'(x_{12}, x_{34})\,\ldots\,d'(x_{12}, x_{34})$ coincide with those used in the expression (\ref{eq:amplitude_VMD_funcs}). The pole at $q^2=0$ does not correspond to any real particle, so it must be excluded using the subtraction procedure:
\begin{equation} \begin{aligned}
&a'(x_{12}, x_{34}) \to \tilde{a}'(0,x_{34}) + \frac{x_{12} M_B^2}{M_V^2}a'(x_{12}, x_{34}),\\ 
&\text{this operation is repeated for } b'(x_{12}, x_{34}), c'(x_{12}, x_{34}), d'(x_{12}, x_{34}), \\
&\tilde{a}'(0,x_{34}) = \tilde{b}'(0,x_{34}) = 0, \quad \tilde{d}'(0,x_{34}) = \frac{Q_B f_B}{M_B} \frac{1}{1 - x_{34}},\\ 
&\tilde{c}'(0,x_{34}) = - \frac{Q_B f_B}{M_B} \frac{1}{1 - x_{34}} + \frac{\tilde{b}'(0,\,x_{34})}{1 - x_{34}}.
\end{aligned} \end{equation}

The amplitude of the diagram in Fig.~\ref{fig:FeynDiag_b} (virtual photon emission by a $b$-quark) does not have resonant poles in the kinematically allowed region. The nearest pole on $q^2$ corresponds to the $\Upsilon(1S)$ meson with a mass twice that of $M_B$. The dominant contribution comes from the cross-channel decay $B^*\rightarrow B^- \gamma^*$: 
\begin{equation} \begin{aligned} \label{eq:AmplitudeBStar_raw}
\mathcal{M}^{(b)} &= \frac{\mathcal{A}}{q^2} \bra{0} \bar{u} \gamma_\mu (1-\gamma^5) b \ket{B^*(k)} \frac{1}{k^2 - M_{B^*}^2} \\
&\times \bra{B^*(k)} \bar{b} \gamma_\nu b \ket{B^-(p)} j^\nu(k_2, k_1) J^\mu(k_4, k_3).
\end{aligned} \end{equation}
Note that the imaginary part in the propagator is absent, as the pole lies outside the kinematically allowed region. Using the hadronic matrix elements (\ref{eq:HadronicME}), we obtain the formula for the amplitude:
\begin{equation} \label{eq:AmplitudeBStar}
\mathcal{M}^{(b)}_{fi} = \frac{1}{3} \frac{\mathcal{A}}{q^2} \frac{M_{B^*} f_{B^*}}{k^2 - M_{B^*}^2}  \frac{2 V_b(q^2)}{M_B + M_{B^*}} \varepsilon_{\mu\nu k q} j^\nu(k_2, k_1) J^\mu(k_4, k_3).
\end{equation}

Finally, the amplitude of the bremsstrahlung diagram in Fig.~\ref{fig:FeynDiag_brem} is given by
\begin{equation} \label{eq:AmplitudeBrem}
\mathcal{M}^{(brem)}_{fi} = \frac{\mathcal{A}}{q^2} (-i) f_{B}~g_{\mu \nu} j^\nu(k_2, k_1) J_\mathrm{(Brem)}^\mu(k_4, k_3),
\end{equation}
where
\begin{equation} \label{eq:BremCurrent} \begin{aligned}
    J_\mathrm{(Brem)}^\mu(k_4, k_3) &= J^\mu(k_4, k_3) + \frac{m_{\ell'}}{(p-k_3)^2-m_{\ell'}^2} \bar{\ell}'(k_4) \gamma^\mu (\hat{p} + m_{\ell'}) (1 - \gamma^5) \nu_{\ell'}(-k_3)\\
    &=J^\mu(k_4, k_3) + \frac{m_{\ell'}}{(p-k_3)^2-m_{\ell'}^2} \tilde{J}^\mu(k_4,k_3,p).
\end{aligned}
\end{equation}
We included the term proportional to $m_{\ell'}$ in (\ref{eq:BremCurrent}), which was neglected in~\cite{danilina2020decays,danilina2024rare}. Note that the phase of the amplitude (\ref{eq:AmplitudeBrem}) differs from the phase of the amplitude $\mathcal{M}^{(brem)}_{fi}$ in Refs.~\cite{danilina2020decays,danilina2024rare}. 

Hence, the total amplitude of the decay $\Bllin$ can be expressed as a sum of three contributions:
\begin{equation} \label{eq:FullAmplitude} \begin{aligned}
&\mathcal{M}^{\text{(NI)}}\left(k_1, k_2, k_3, k_4\right) = \frac{\mathcal{A}}{q^2} j^\nu(k_2, k_1) J^\mu(k_4, k_3) \\
&\times  \left[ \frac{a(x_{12}, x_{34})}{M_B} \varepsilon_{\mu\nu k q} - i M_B b(x_{12}, x_{34}) g_{\mu\nu} - 2i \frac{d(x_{12}, x_{34}) k_\mu - c(x_{12}, x_{34}) q_\mu}{M_B} k_\nu \right] \\
&- i \frac{\mathcal{A}}{q^2} f_{B}~g_{\mu \nu} \frac{m_{\ell'}}{(p-k_3)^2-m_{\ell'}^2} j^\nu(k_2, k_1) \tilde{J}^\mu(k_4, k_3,p) \\
& \equiv \mathrm{F}_{\mu \nu} (q,k) j^\nu(k_2,k_1) J^\mu(k_4,k_3) + \mathrm{G}_{\mu \nu} (p,q,k_3) j^\nu(k_2,k_1) \tilde{J}^\mu(k_4,k_3,p).
\end{aligned} \end{equation}

Now consider the decay $B^- (p) \rightarrow \ell^+ (k_1) \ell^- (k_2) \bar{\nu}_{\ell} (k_3) \ell^- (k_4)$  where the final-state leptons are identical (i.e., $\ell = \ell'$). One can obtain the amplitude of this decay by anti-symmetrizing the amplitude (\ref{eq:FullAmplitude}) under $k_2 \leftrightarrow k_4$:
\begin{equation} \label{eq:amplitude_identical_terms} \begin{aligned}
    &\mathcal{M}^{\text{(I)}} \left(k_1, k_2, k_3, k_4\right) = \frac{1}{\sqrt{2}}\left(\mathcal{M}^{\text{(NI)}}\left(k_1, k_2, k_3, k_4\right) - \mathcal{M}^{\text{(NI)}}\left(k_1, k_4, k_3, k_2\right) \right)\\
    &= \frac{1}{\sqrt{2}}\left(\mathrm{F}_{\mu \nu} (q,k) j^\nu(k_2,k_1) J^\mu(k_4,k_3) + \mathrm{G}_{\mu \nu} (p,q,k_3) j^\nu(k_2,k_1) \tilde{J}^\mu(k_4,k_3,p)\right.\\
    &\left. - \mathrm{F}_{\mu \nu} (\tilde{q},\tilde{k}) j^\nu(k_4,k_1) J^\mu(k_2,k_3) - \mathrm{G}_{\mu \nu} (p,\tilde{q},k_3) j^\nu(k_4,k_1) \tilde{J}^\mu(k_2,k_3,p)\right).
\end{aligned} \end{equation}
It is unfeasible to calculate the square of this amplitude analytically using the standard method due to an immense number of interference terms. Therefore, we employ the method of Orthogonal Amplitudes, which is described in the next section.

\section{The method of Orthogonal Amplitudes}

The matrix element calculation is making use of the method of Orthogonal Amplitudes~\cite{baranov1996production,baranov1997semiperturbative,baranov2003production,baranov2004production,baranov2006production,baranov2007generalization}. 
This method is aimed at constructing a convenient orthogonal basis in the space of amplitudes. 
The amplitude of any physical process can then be represented as a decomposition  (a linear combination of the basic amplitudes $w_i$):
\begin{equation}
{\M} = \sum_{i} c_i \frac{\w_i}{|\w_i|^2}
\end{equation}
where the projection coefficients $c_i$ are found as a sum over polarizations:
\begin{equation}
c_i = \sum_s \M \bar{\w}_i
\end{equation}

The desired expression of squared matrix element is then given by
\begin{equation}
|{\M}|^2 = \sum_{i} \frac{(c_i\cdot c_i^*)}{|\w_i|^2}
\end{equation}
where due to the orthogonality of the basic amplitudes $\w_i$ the cross terms vanish.

We emphasize that the coefficients $c_i$ are just complex numbers. The contributions from all diagrams are summed into a single complex number $c_i$ and when we square this number we automatically take into account all interference terms.

This is an essential technical advantage of the method of Orthogonal Amplitudes. The amount of computation and the length of the output expressions are now proportional to the number of considered Feynman diagrams, say N, in contrast to the conventional technique, thus requiring $N(N-1)/2$ computations.

Let us consider a Feynman diagram with a single fermion line ending with particles of momenta $p$ and $q$.
The general structure of the amplitude is $\mathcal{M} = \bar{\ell}(p)\, \hat{O}\, \ell(q)$, where $\hat{O}$ is an operator expressed in terms of $\gamma$-matrices and their contractions with four-vectors. Dirac spinors $\bar{\ell}(p), \ell(q)$ are assumed to obey Dirac equations.

We start by introducing auxiliary four-vectors $u$ and $v$ which will be used to construct a convenient orthogonal basis.
The auxiliary vectors are chosen to be orthogonal to each other and to the p and q vectors:
$$ (u,v)=0;\; (u,p)=0;\; (u,q)=0;\; (v,p)=0;\; (v,q)=0. $$
Otherwise, $u$ and $v$ are arbitrary. 

The standard basis in the operator space consist of 16 matrices:
{$I,\;\gamma^{\mu},\;\sigma^{\mu\nu},\;\gamma_5\gamma^{\mu},\;\gamma_5$}.
Note, the unit matrix $I$ is unique, and the same in any basis.

In the set of four matrices $\gamma^{\mu}$, the Lorentz index $\mu$ counts
independent directions in the spacetime. In our technique, these independent 
directions are represented by the vectors $p$, $q$, $u$, $v$. 

In terms of {vectors $p$, $q$, $u$, $v$} instead of the $\gamma^{\mu}$ we use ${\not{\!p}},\;{\not{\!q}},\;\not{\!u},\;\not{\!v}$.
With the use of Dirac equation the matrices ${\not{\!p}}$ and ${\not{\!q}}$
can be reduced to the corresponding fermion masses (the unit matrix times the fermion mass). 
So, in the set ${\not{\!p}},\;{\not{\!q}},\;\not{\!u},\;\not{\!v}$ only {$\not{\!u},\;\not{\!v}$} are linearly independent.

With the use of the identity 
$\gamma_5=i\gamma^0\,\gamma^1\,\gamma^2\,\gamma^3$ and $\sigma^{\mu\nu}= \frac{i}{2}[\gamma^{\mu}\gamma^{\nu} - \gamma^{\nu}\gamma^{\mu}]$ all combinations can be accordingly represented by the vectors {$p$, $q$, $u$, $v$}. 

Finally, the number of independent operators can be reduced from 16 to 4 and we obtained expressions for amplitudes $\w_i$ which form an orthogonal basis:
\begin{equation}
\label{eq:OAbasis}
\begin{aligned}
\w_1 &= \bar{\ell}(p) \quad \;\;I \quad &\ell(q)
    &\qquad \text{or} \qquad &  &\bar{\ell}(p) \quad \gamma_5\not{\!u}\not{\!v} \; &\ell(q) \\
\w_2 &= \bar{\ell}(p) \quad \;\not{\!u} \quad &\ell(q)
    &\qquad \text{or} \qquad & &\bar{\ell}(p) \quad \; \gamma_5\not{\!v}  &\ell(q) \\
\w_3 &= \bar{\ell}(p) \quad \;\not{\!v} \quad  &\ell(q)
    &\qquad \text{or} \qquad & &\bar{\ell}(p)\quad \; \gamma_5\not{\!u}  &\ell(q) \\
\w_4 &= \bar{\ell}(p) \quad  \not{\!u}\!\not{\!v} \quad &\ell(q)
    &\qquad \text{or} \qquad & &\bar{\ell}(p) \quad \;\; \gamma_5 &\ell(q)
\end{aligned}
\end{equation}

Each amplitude $\w_i$ can be represented in two equivalent ways: with ('axial set') or without ('vector set') $\gamma_5$ matrix. These representations of each basic amplitude $\w_i$ differ only by a purely imaginary scalar coefficient. The choice of the basis depends on the number of $\gamma_5$ matrices appearing in the amplitude. The 'vector set' is used when amplitude contains an even number of $\gamma_5$ matrices. The 'axial set' is preferred when number of $\gamma_5$ is odd. It helps to simplify numerical calculations by avoiding the appearance of Levi-Civita tensors in the output expressions.

The method can be easily generalized to the case of several fermion lines.
For each fermion pair with momenta $p_k, q_k$, where $k=1,\ldots n$ one should construct orthogonal auxiliary pair $u_k, v_k$. 
Then, for each set of vectors $p_k, q_k, u_k, v_k$, the basis of orthogonal amplitudes $\w_i^{(k)}$ should be found. The amplitude then can be represented as a linear combination of the overall basis, which is the direct product of these: 
$$
\w_{i_1}^{(k_1)}\otimes\w_{i_2}^{(k_2)}\otimes \ldots \otimes\w_{i_n}^{(k_n)}.
$$ 
\noindent The dimension of this basis is evidently $d = 4^n$.

\section{Numerical results}

In the case with non-identical leptons in the final state, the calculations were performed for the decays $\Bmmne$ and $\Beemn$. In the case with identical leptons in the final state, the calculations were performed for decays $\Bmmmn$ and $\Beeen$. Only normalized distributions for decays $\Bmmne$ and $\Bmmmn$ are presented due to other graphs being similar in shape and features.

\begin{figure}[htbp!]
    \begin{minipage}{0.49\textwidth}
        \centering
        \includegraphics[width=1.0\linewidth]{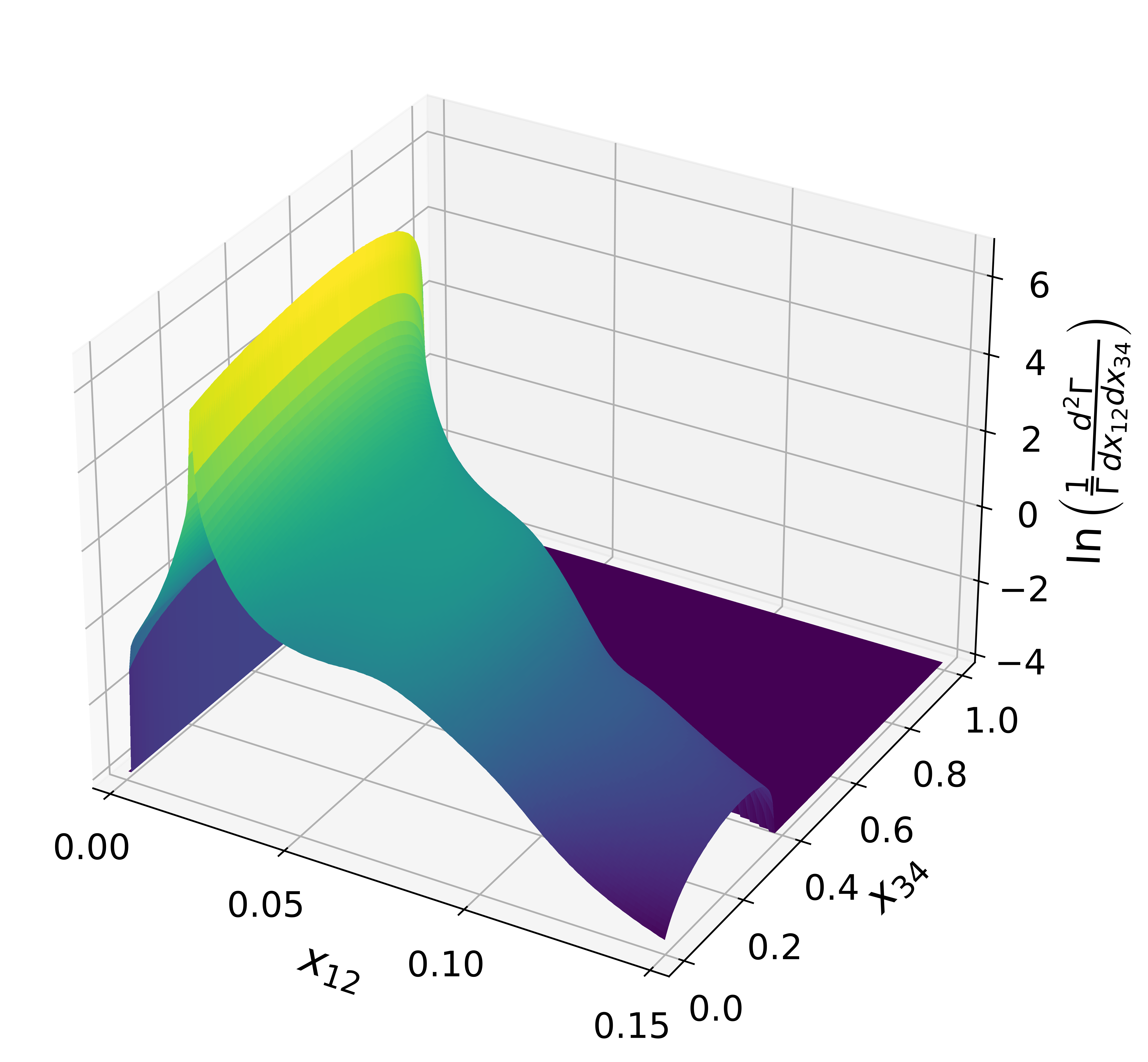}
    \end{minipage}
    \begin{minipage}{0.49\textwidth}
        \centering
        \includegraphics[width=1.0\linewidth]{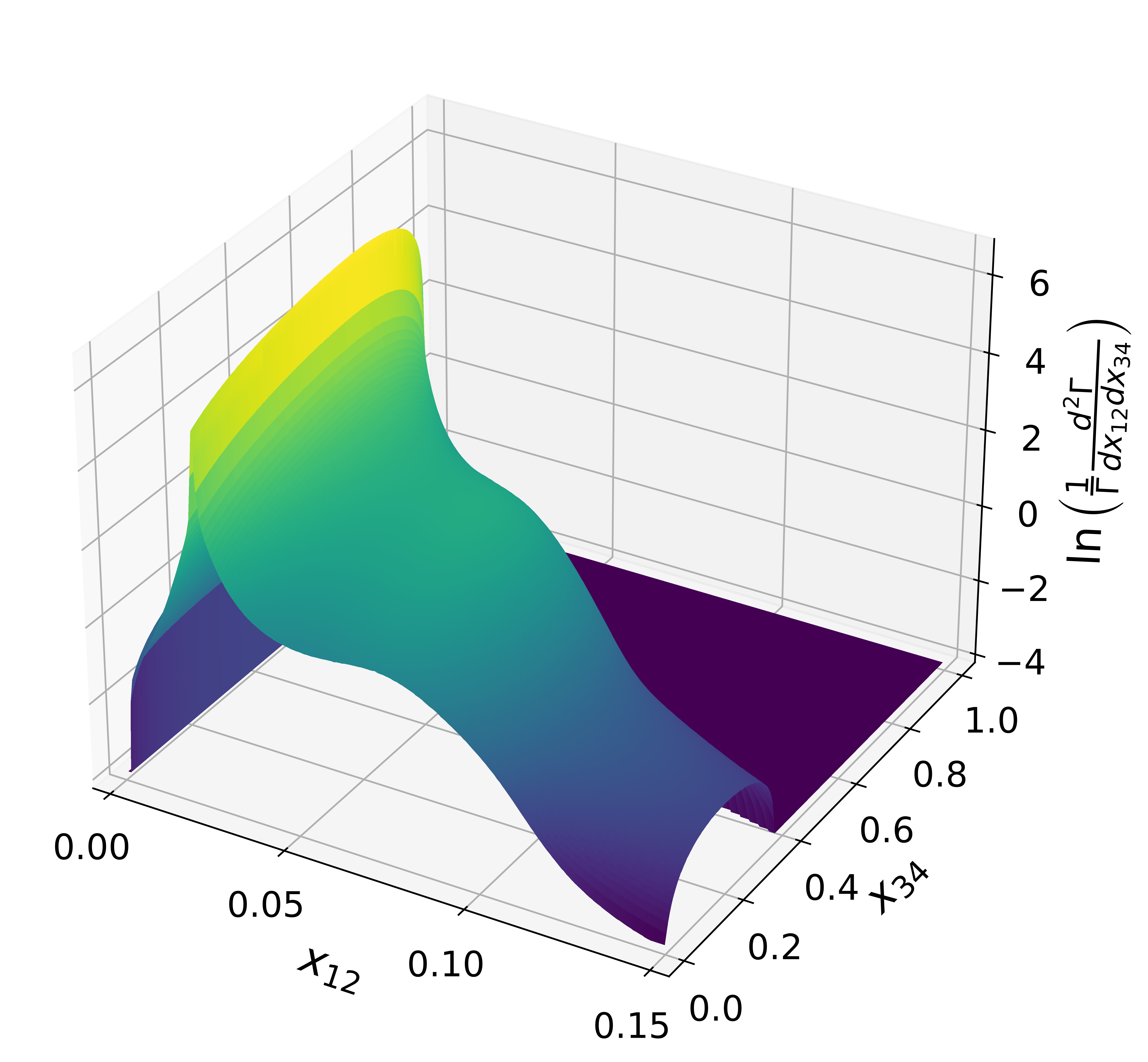}
    \end{minipage}
    \caption{Double differential distribution $\frac{1}{\Gamma}\frac{d^2\Gamma(\Bmmne)}{dx_{12} dx_{34}}$ calculated with the dispersion approach~\cite{melikhov2000weak} (left) and with the quasi-potential approach~\cite{faustov2022relativistic,galkin2026exclusive} (right) to the relativistic quark model. \label{pic:mmne_DDD_x12x34}}
\end{figure}

Let us begin with the case with non-identical leptons in the final state. The double differential distribution over the dimensionless invariant masses $(x_{12}, x_{34})$ for the decay $\Bmmne$ is presented in Fig.~\ref{pic:mmne_DDD_x12x34}. The high ridge of the narrow $\omega(782)$ resonance at $x_{12} \approx 0.02$ introduces the dominant contribution to the partial width. In the region $x_{12} \in [0.05,0.10]$ the heavier resonant contributions form a shelf-like structure. Compared to our previous work~\cite{Bagdatova2025}, the contributions from the excited resonances are less pronounced, which is a direct consequence of the phase adjustments. The distributions obtained with the two different form factor models are almost indistinguishable.

\begin{figure}[htbp!]
    \begin{minipage}{0.49\textwidth}
        \centering
        \includegraphics[width=1.0\linewidth]{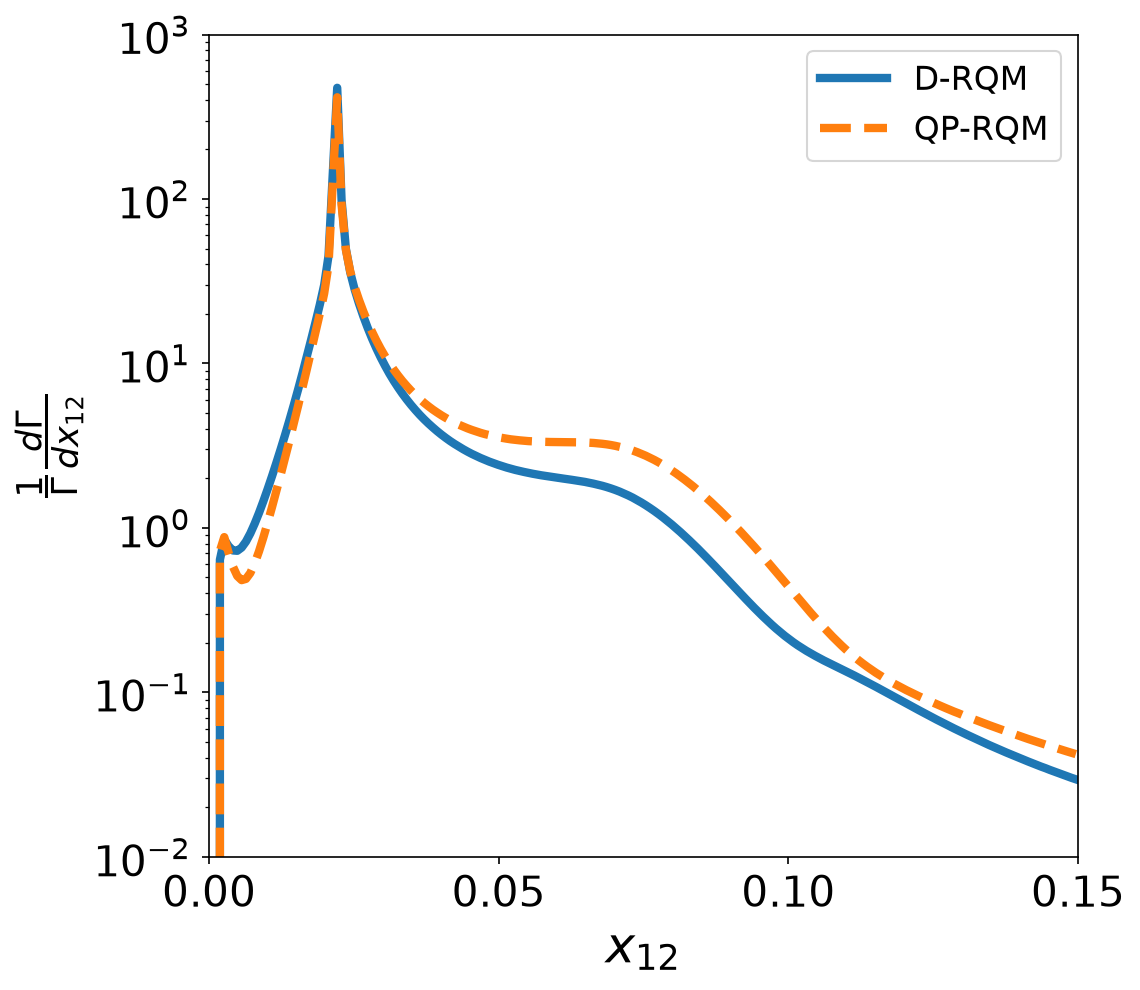}
    \end{minipage}
    \begin{minipage}{0.49\textwidth}
        \centering
        \includegraphics[width=1.0\linewidth]{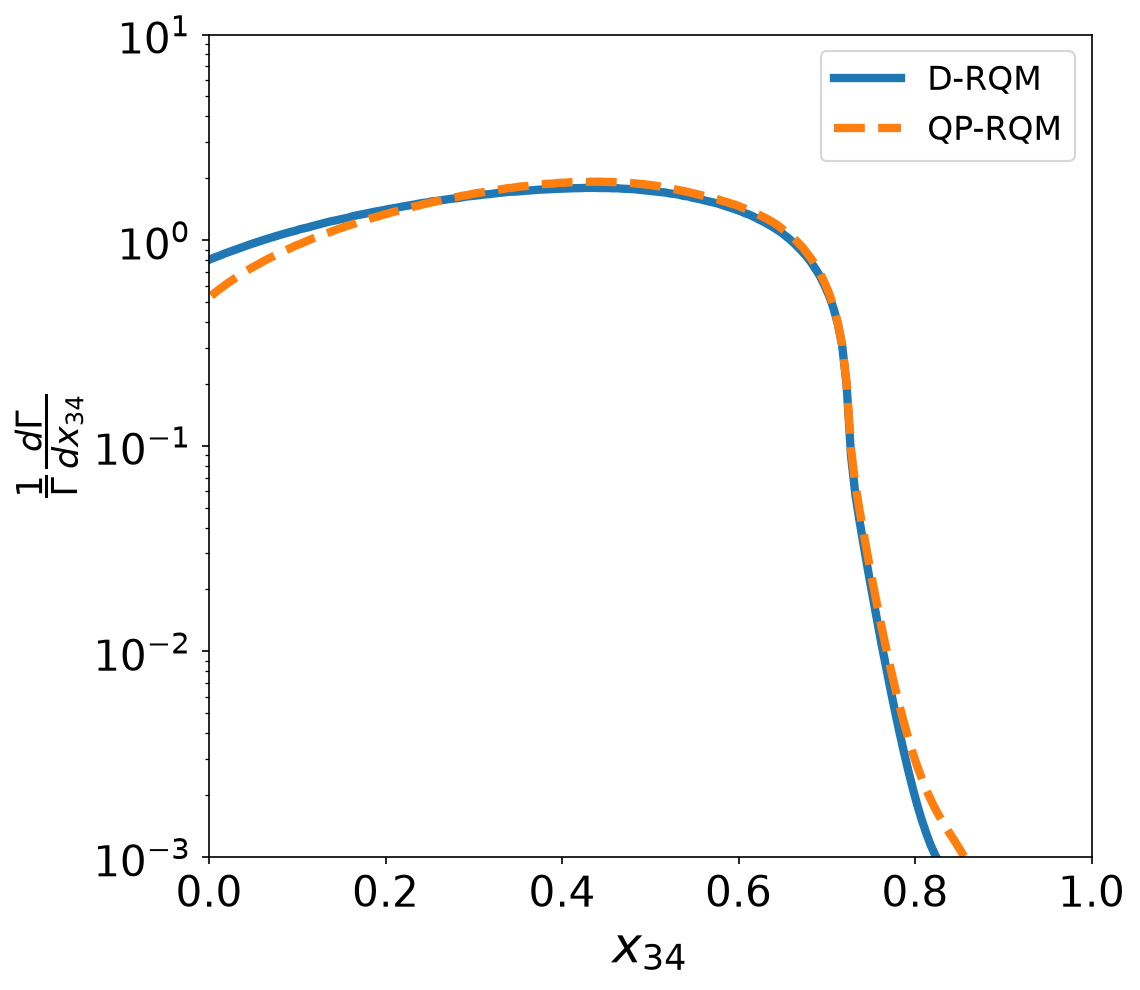}
    \end{minipage}
    \caption{Differential distributions $\frac{1}{\Gamma}\frac{d^2\Gamma(\Bmmne)}{dx_{12} dx_{34}}$ (left) and $\frac{1}{\Gamma}\frac{d^2\Gamma(\Bmmne)}{dx_{34} dx_{12}}$ (right).\label{pic:mmne_SDD_x12_x34}}
\end{figure}

The differential distributions over $x_{12}$ and over $x_{34}$ for the decay $\Bmmne$ are presented in Fig.~\ref{pic:mmne_SDD_x12_x34}. In the distribution over $x_{12}$, a broad peak of the $\rho^0(770)$ resonance appears as a wide background to the narrow $\omega(782)$ peak. The shelf formed by the excited resonances $\rho^0(1450),\, \rho^0(1700),\, \omega(1420),$ and $\omega(1650)$ is present in the region $x_{12} \in [0.05,0.10]$. Due to the subtraction procedure, the photon pole is heavily suppressed. The difference between the distributions obtained with the two models is more noticeable in the lower $x_{12}$ region and in the excited resonance region, though it is not substantial. In the distribution over $x_{34}$ a sharp change is present at $x_{34} \approx 0.73$, determined by the kinematic restrictions on the dominant $\omega(782)$ resonance. This behavior is consistent with the results of our previous work~\cite{Bagdatova2025}.

\begin{figure}[htbp!]
    \begin{minipage}{0.49\textwidth}
        \centering
        \includegraphics[width=1.0\linewidth]{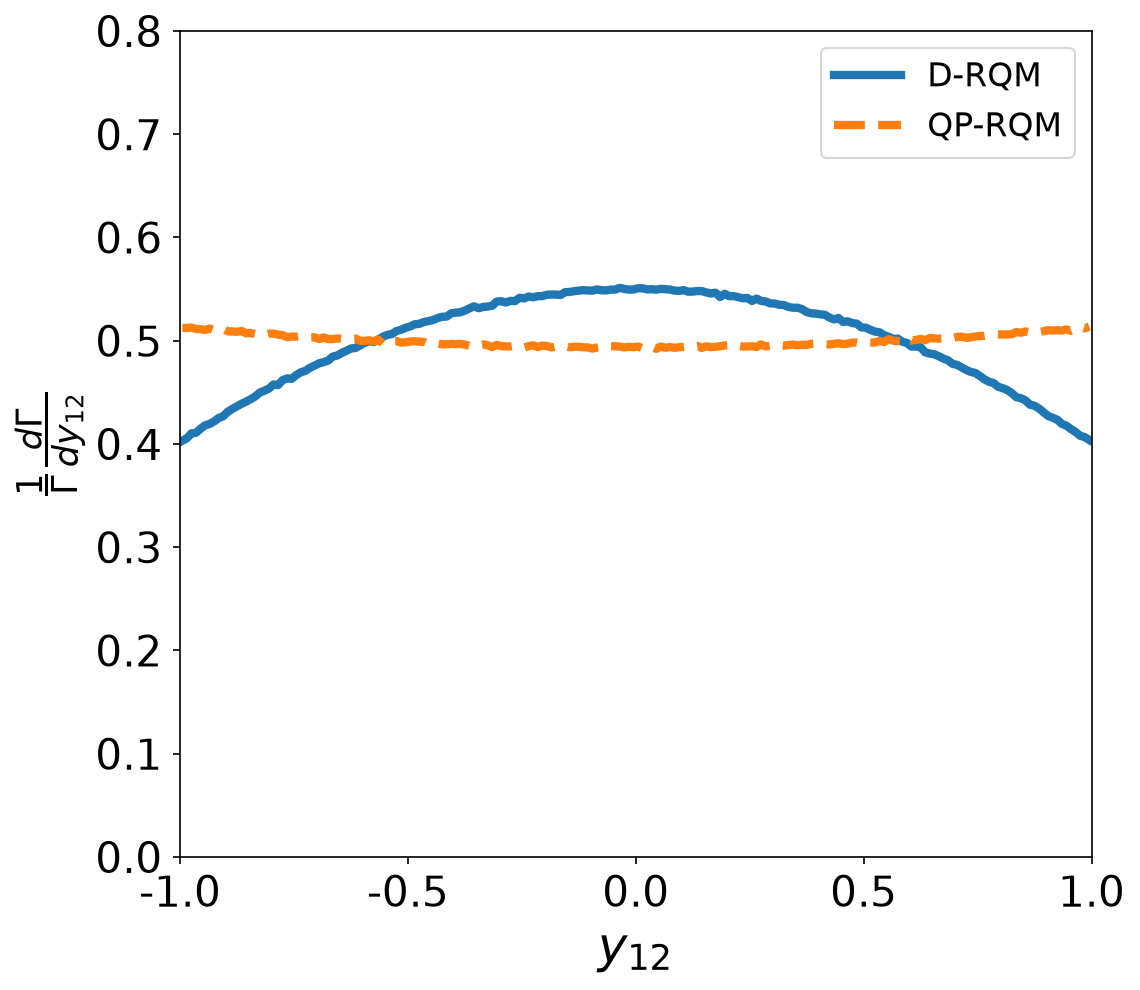}
    \end{minipage}
    \begin{minipage}{0.49\textwidth}
        \centering
        \includegraphics[width=1.0\linewidth]{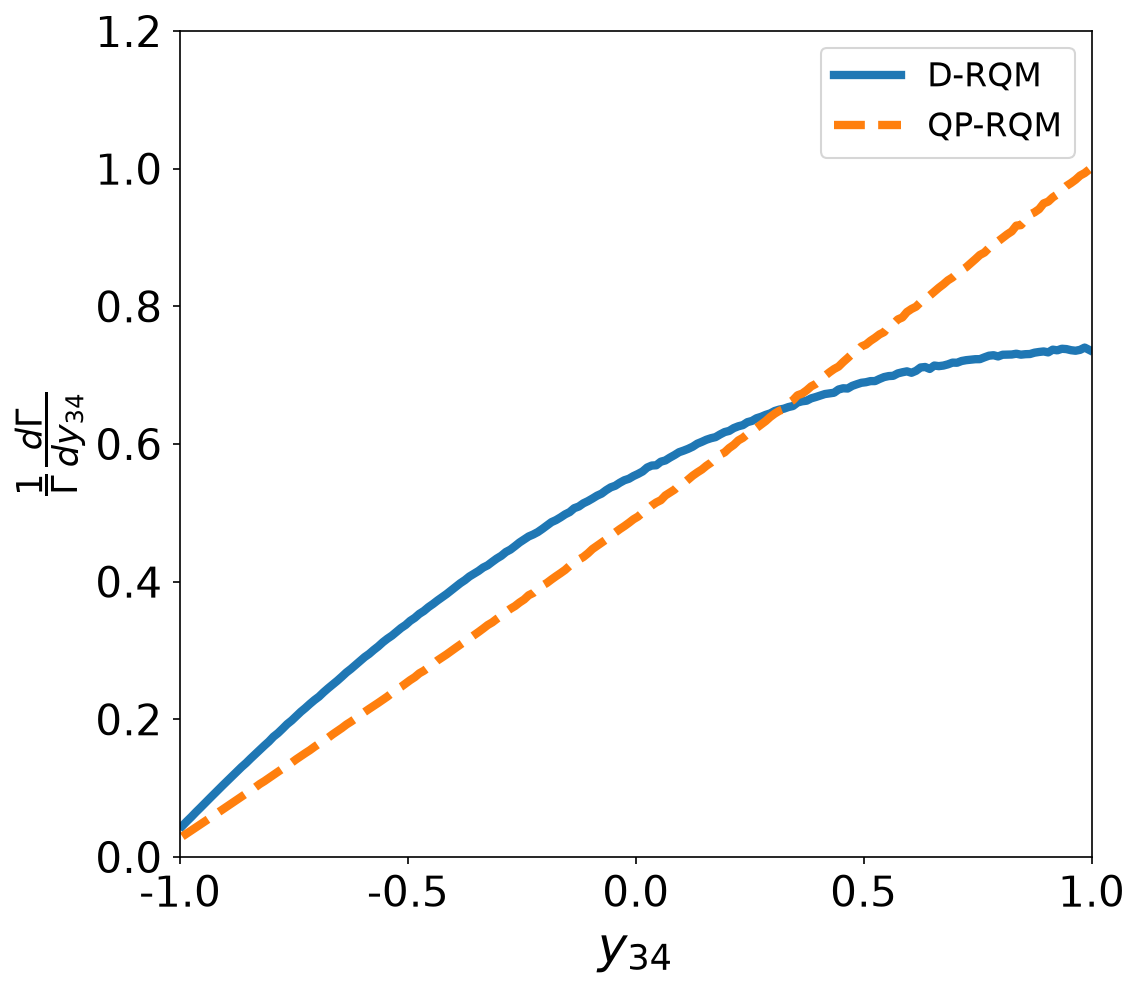}
    \end{minipage}
    \caption{Angular differential distributions $\frac{1}{\Gamma}\frac{d^2\Gamma(\Bmmne)}{dy_{12} dy_{34}}$ (left) and $\frac{1}{\Gamma}\frac{d^2\Gamma(\Bmmne)}{dy_{34} dy_{12}}$ (right).\label{pic:mmne_SDD_theta}}
\end{figure}

The angular differential distributions over $y_{12}$ and $y_{34}$ for the decay $\Bmmne$ are presented in Fig.~\ref{pic:mmne_SDD_theta}. The distribution over $y_{12}$ is similar to our earlier result repoted in Ref.~\cite{danilina2020decays} if the form factor set from the dispersion approach is used, but the height ratio between the peak and the sides is different. If the form factor set from the quasi-potential approach is used, the distribution over $y_{12}$ is almost flat. Furthermore, the distribution over $y_{34}$ differs significantly from the result of our earlier work. One reason for this effect is the introduction of non-zero leptonic masses, which alters the shape of the distribution, removing the central broad peak. The two form factor models yield different results, with the quasi-potential approach producing almost a linear distribution, while the dispersion approach produces a curve closer to the previous result. Overall, it seems that the angular distributions are highly dependent on the form factor model used in the calculations.

\begin{figure}[htbp!]
    \begin{minipage}{0.49\textwidth}
        \centering
        \includegraphics[width=1.0\linewidth]{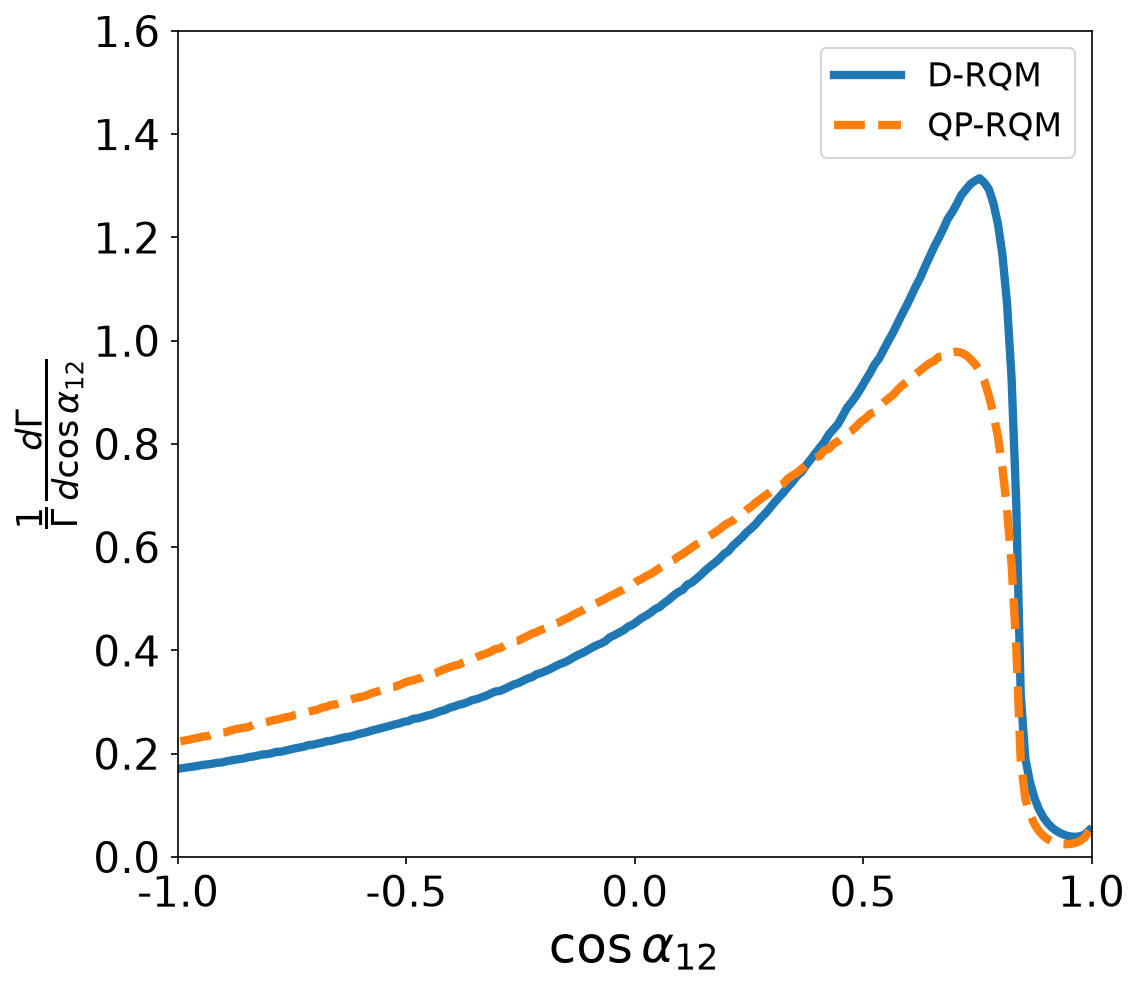}
    \end{minipage}
    \begin{minipage}{0.49\textwidth}
        \centering
        \includegraphics[width=1.0\linewidth]{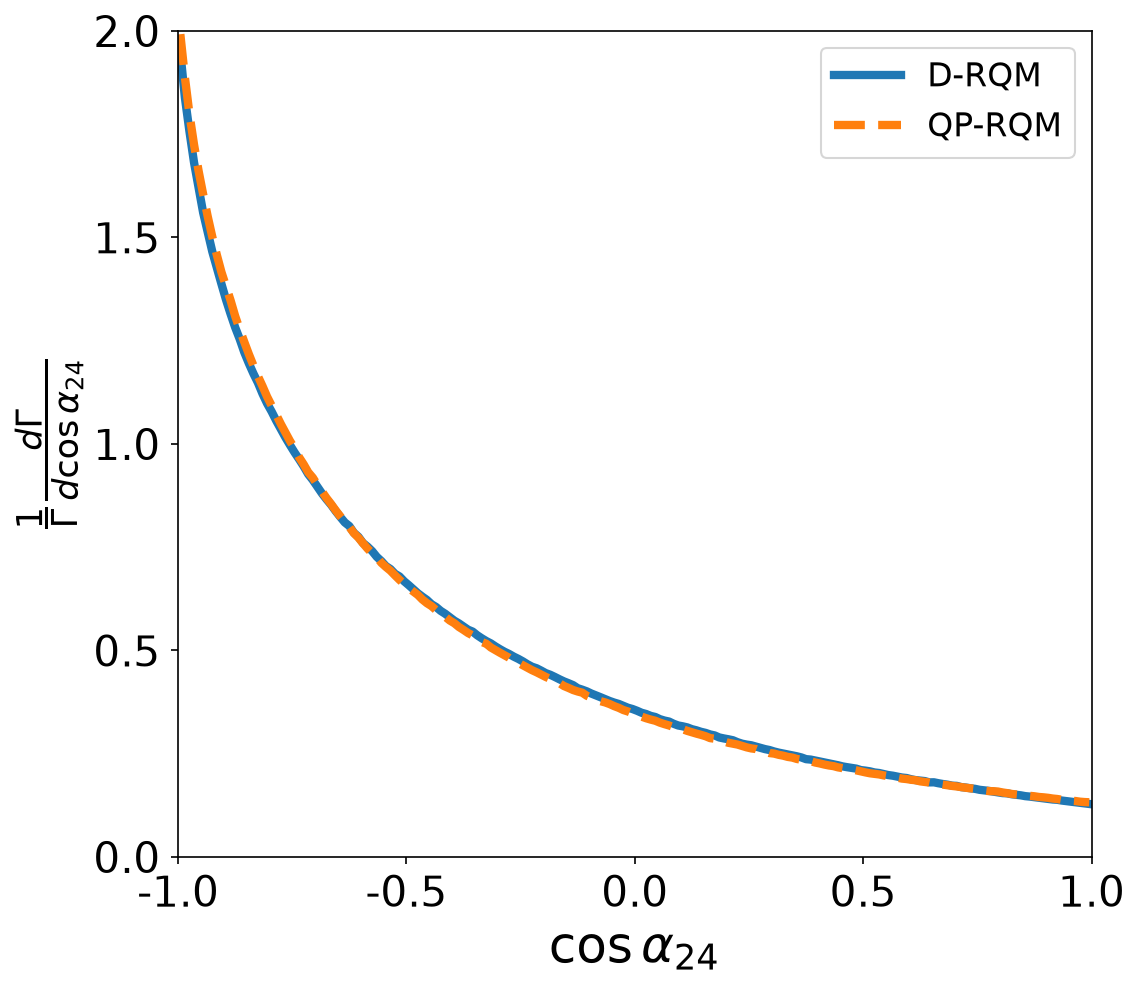}
    \end{minipage}
    \caption{Angular differential distributions $\frac{1}{\Gamma}\frac{d^2\Gamma(\Bmmne)}{d\cos{\alpha_{12}}}$ (left) and $\frac{1}{\Gamma}\frac{d^2\Gamma(\Bmmne)}{d\cos{\alpha_{24}}}$ (right).\label{pic:mmne_SDD_alpha}}
\end{figure}

The angular differential distributions over $\cos \alpha_{12}$ and $\cos \alpha_{24}$ for the decay $\Bmmne$ are presented in Fig.~\ref{pic:mmne_SDD_alpha}. The distribution over $\alpha_{12}$ exibits a sharp decline at $\cos \alpha_{12} \approx 0.9$ due to the kinematic restrictions on the dominant $\omega(782)$ resonance. The height of a resulting peak is sensitive to the form factor model used in the calculations. The distribution over $\cos \alpha_{24}$ is monotonous with a maximum at $\cos \alpha_{24} = -1$. At $\cos \alpha_{24} = 1$, the distribution is dependent on lepton masses, with non-zero masses resulting in a non-zero value. This is the case for most angular distributions presented in this work. The differential distribution over $\cos \alpha_{14}$ is identical to the distribution over $\cos \alpha_{24}$ thus it is not presented here.

\begin{figure}[htbp!]
    \begin{minipage}{0.32\textwidth}
        \centering
        \includegraphics[width=1.0\linewidth]{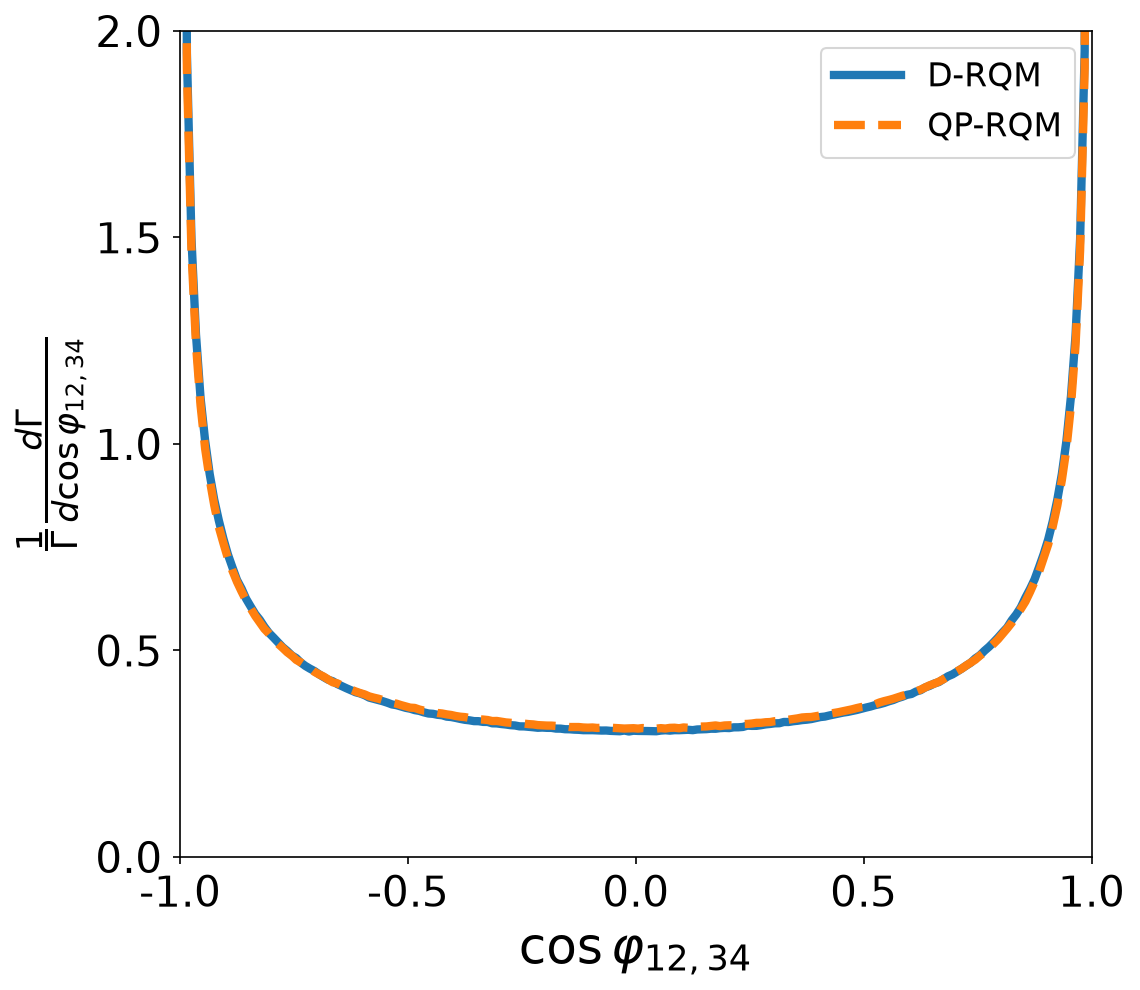}
    \end{minipage}
    \begin{minipage}{0.32\textwidth}
        \centering
        \includegraphics[width=1.0\linewidth]{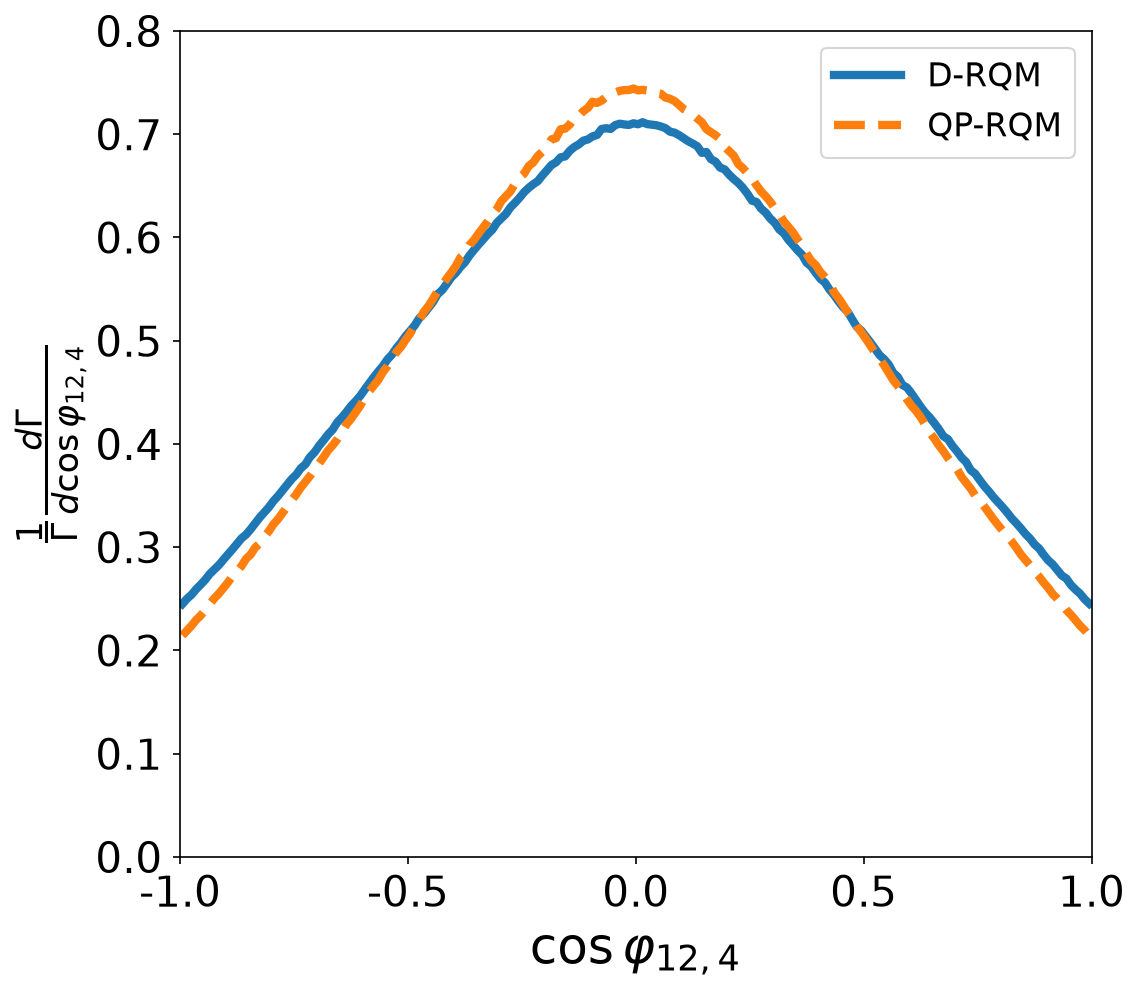}
    \end{minipage}
    \begin{minipage}{0.32\textwidth}
        \centering
        \includegraphics[width=1.0\linewidth]{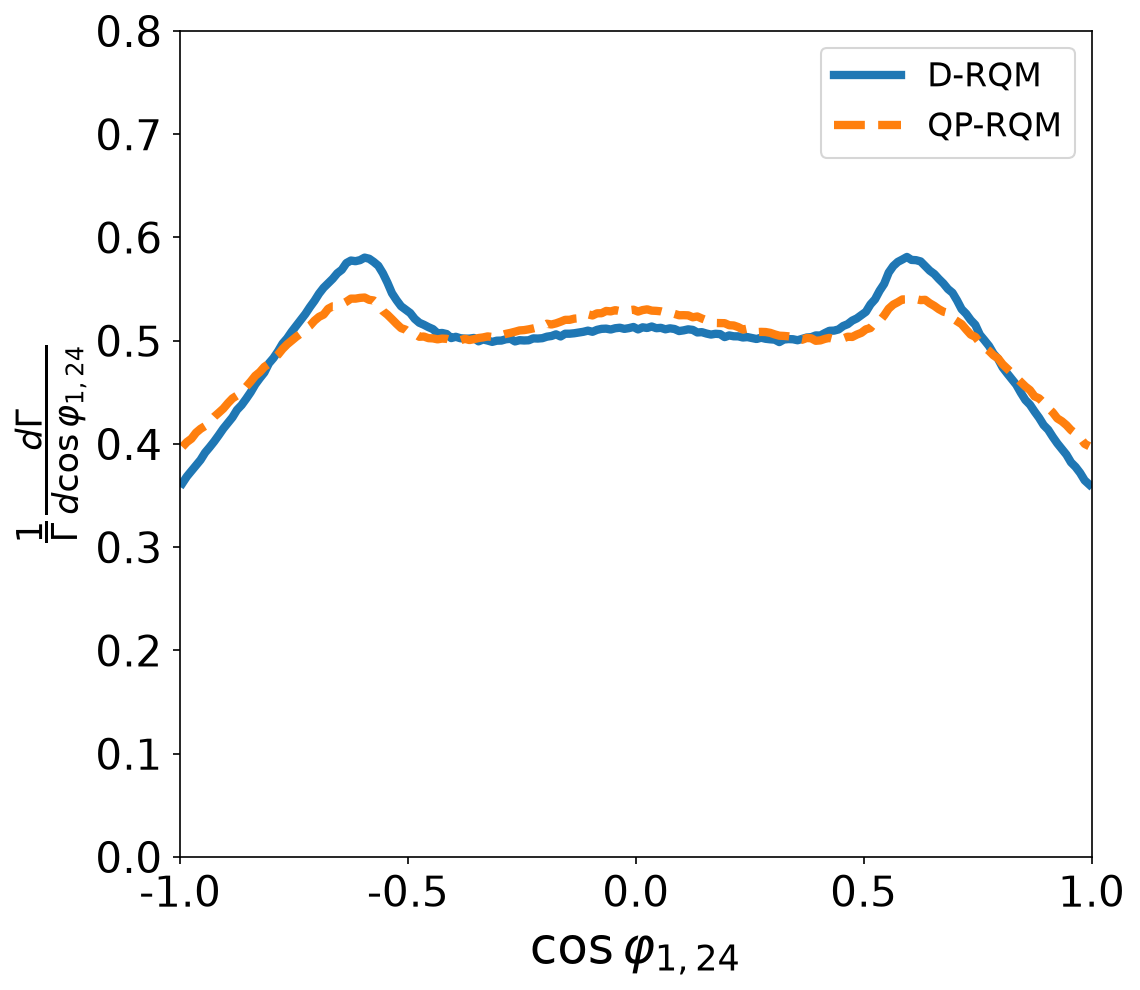}
    \end{minipage}
    \caption{Angular differential distributions $\frac{1}{\Gamma}\frac{d^2\Gamma(\Bmmne)}{d\cos{\varphi_{12,34}}}$ (left), $\frac{1}{\Gamma}\frac{d^2\Gamma(\Bmmne)}{d\cos{\varphi_{12,4}}}$ (center), and $\frac{1}{\Gamma}\frac{d^2\Gamma(\Bmmne)}{d\cos{\varphi_{1,24}}}$ (right).\label{pic:mmne_SDD_phi}}
\end{figure}

The angular differential distributions over $\cos \varphi_{12,34}$, $\cos \varphi_{12,4}$, and $\cos \varphi_{1,24}$ for the decay $\Bmmne$ are presented in Fig.~\ref{pic:mmne_SDD_phi}. The distribution over $\cos \varphi_{12,34}$ is symmetric, as are the other two distributions, with sharp maxima at $\cos \varphi_{12,34} = \pm 1$. It is similar in shape to the corresponding distribution over $\cos \varphi$ obtained in Ref.~\cite{danilina2020decays}. In the distribution over $\cos \varphi_{12,4}$, a broad peak at $\cos \varphi_{12,4} = 0$ is prevalent with no other major features. The distribution over $\cos \varphi_{1,24}$ exibits two distinct peaks at $\cos \varphi_{1,24} = \pm 0.6$ resembling cat ears. A less pronounced peak at $\cos \varphi_{1,24} = 0$ is also present. The choice of the form factor model affects the height ratio between the central peak and the 'cat ears'.

\begin{figure}[htbp!]
    \begin{minipage}{0.49\textwidth}
        \centering
        \includegraphics[width=1.0\linewidth]{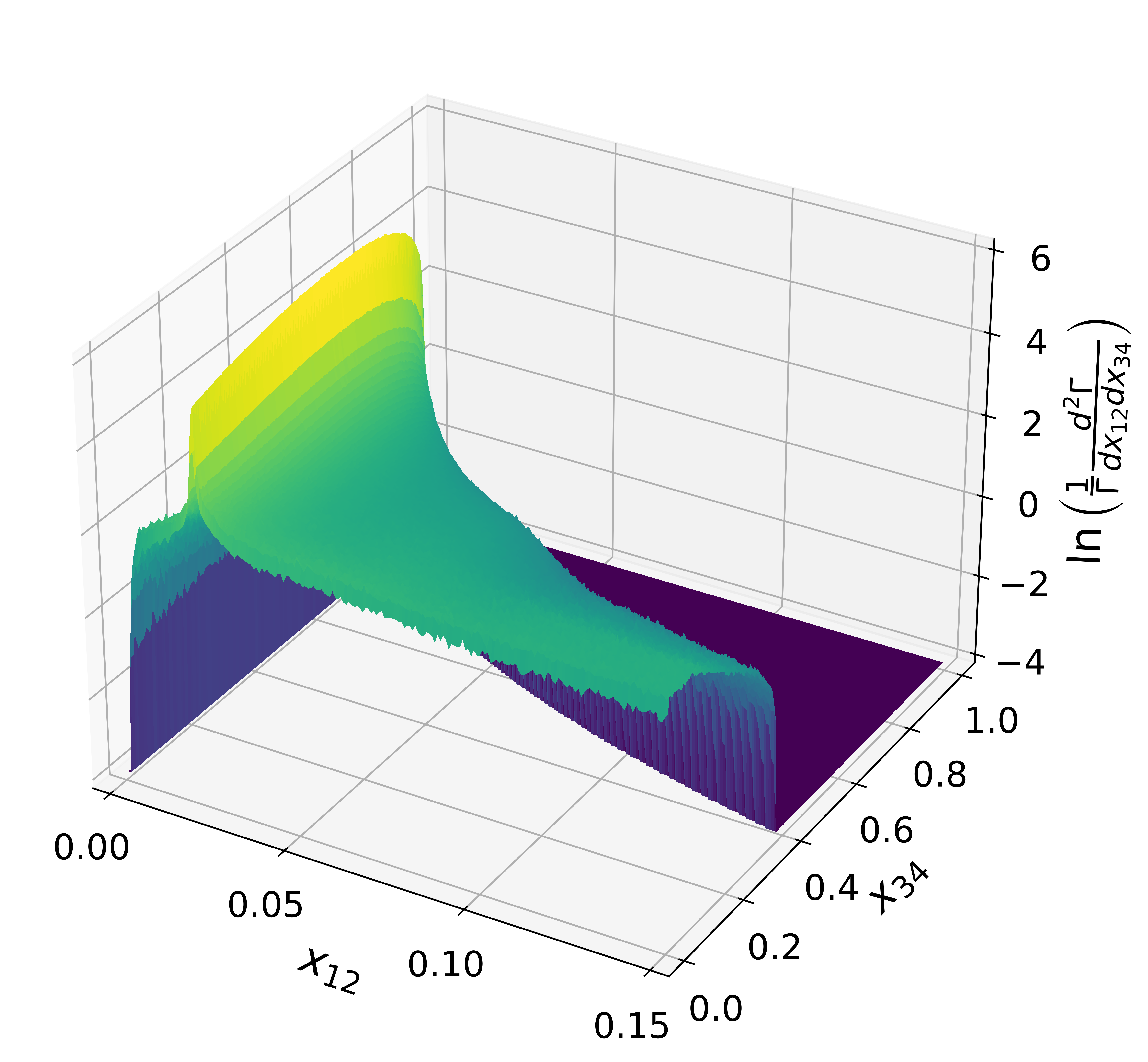}
    \end{minipage}
    \begin{minipage}{0.49\textwidth}
        \centering
        \includegraphics[width=1.0\linewidth]{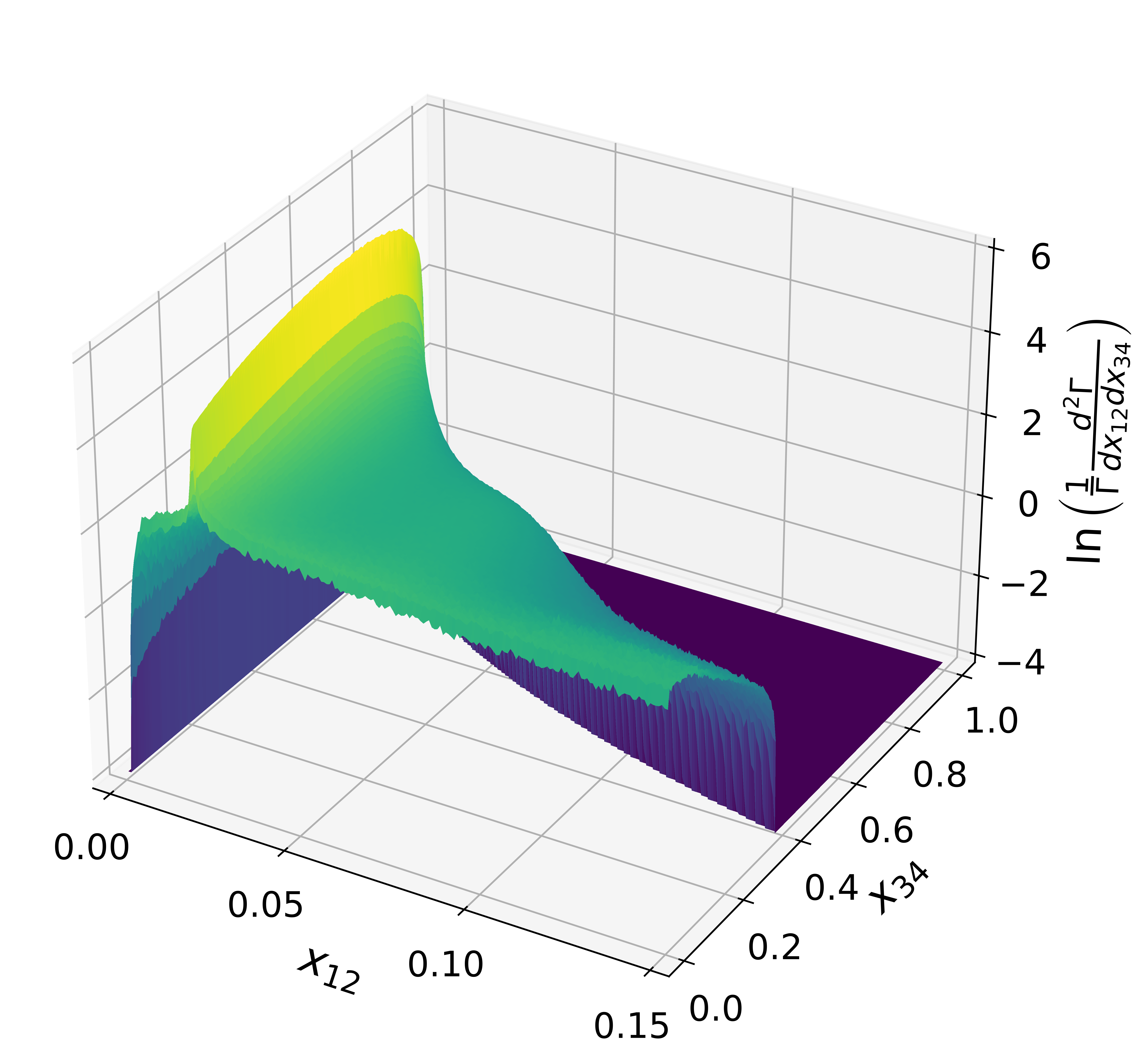}
    \end{minipage}
    \caption{Double differential distribution $\frac{1}{\Gamma}\frac{d^2\Gamma(\Bmmmn)}{dx_{12} dx_{34}}$ calculated with the dispersion approach~\cite{melikhov2000weak} (left) and with the quasi-potential approach~\cite{faustov2022relativistic,galkin2026exclusive} (right) to the relativistic quark model.\label{pic:mmmn_DDD_x12x34}}
\end{figure}

Now we turn our attention to the case with identical leptons in the final state. The double differential distribution over the dimensionless invariant masses $(x_{12}, x_{34})$ for the decay $\Bmmmn$ is presented in Fig.~\ref{pic:mmmn_DDD_x12x34}. This distribution inherits many features from the corresponding differential distribution of the decay $\Bmmne$ (Fig.~\ref{pic:mmne_DDD_x12x34}), such as narrow $\omega(782)$ resonant ridge and the shelf formed by the excited resonances. In contrast to the distribution of $\Bmmne$, an almost constant component is present at low values of $x_{34}$, which corresponds to the resonance over the dimensionless invariant mass $x_{14}$. The distributions obtained with the two different form factor models are almost indistinguishable in this case as well.

\begin{figure}[htbp!]
    \begin{minipage}{0.49\textwidth}
        \centering
        \includegraphics[width=1.0\linewidth]{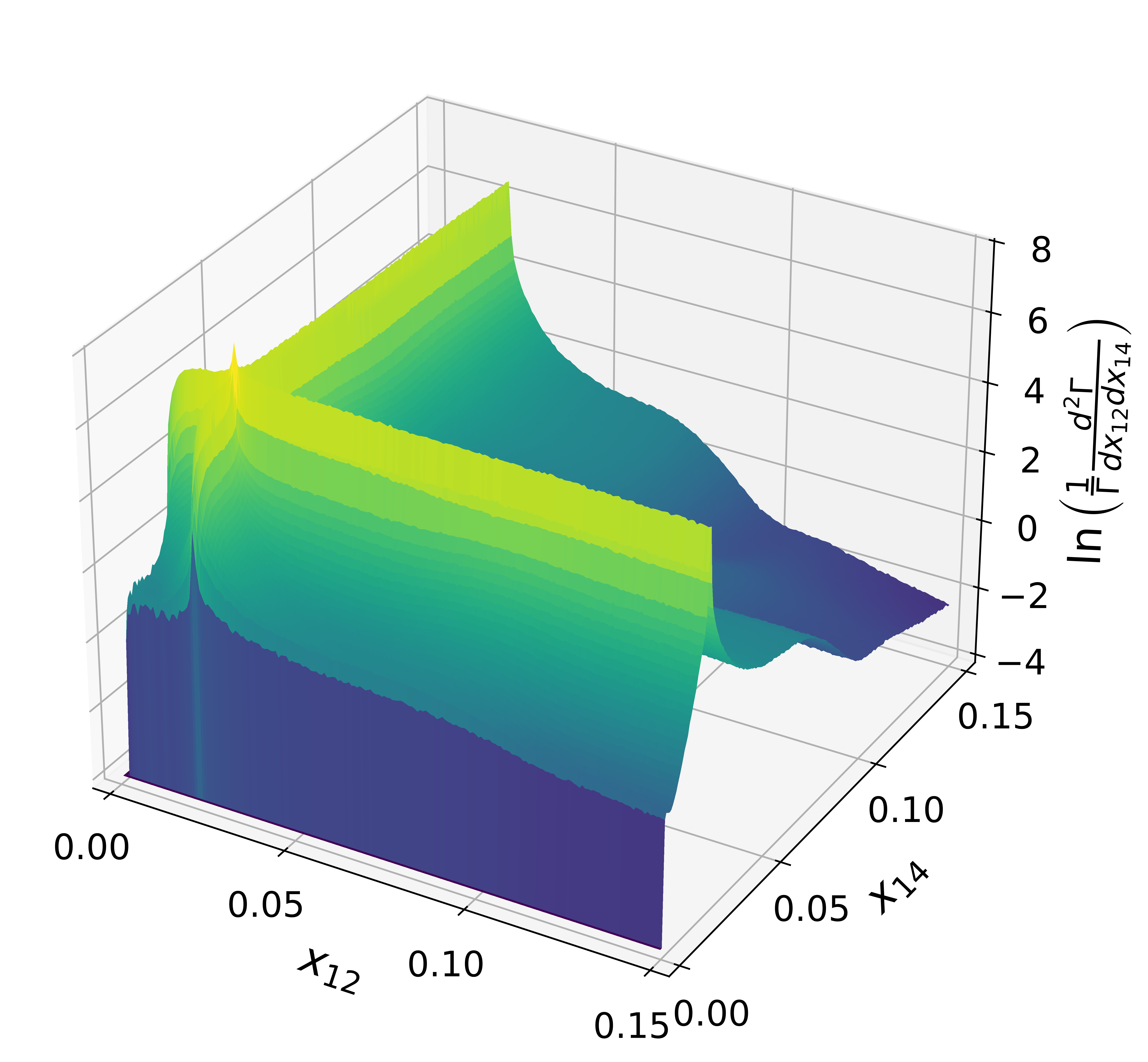}
    \end{minipage}
    \begin{minipage}{0.49\textwidth}
        \centering
        \includegraphics[width=1.0\linewidth]{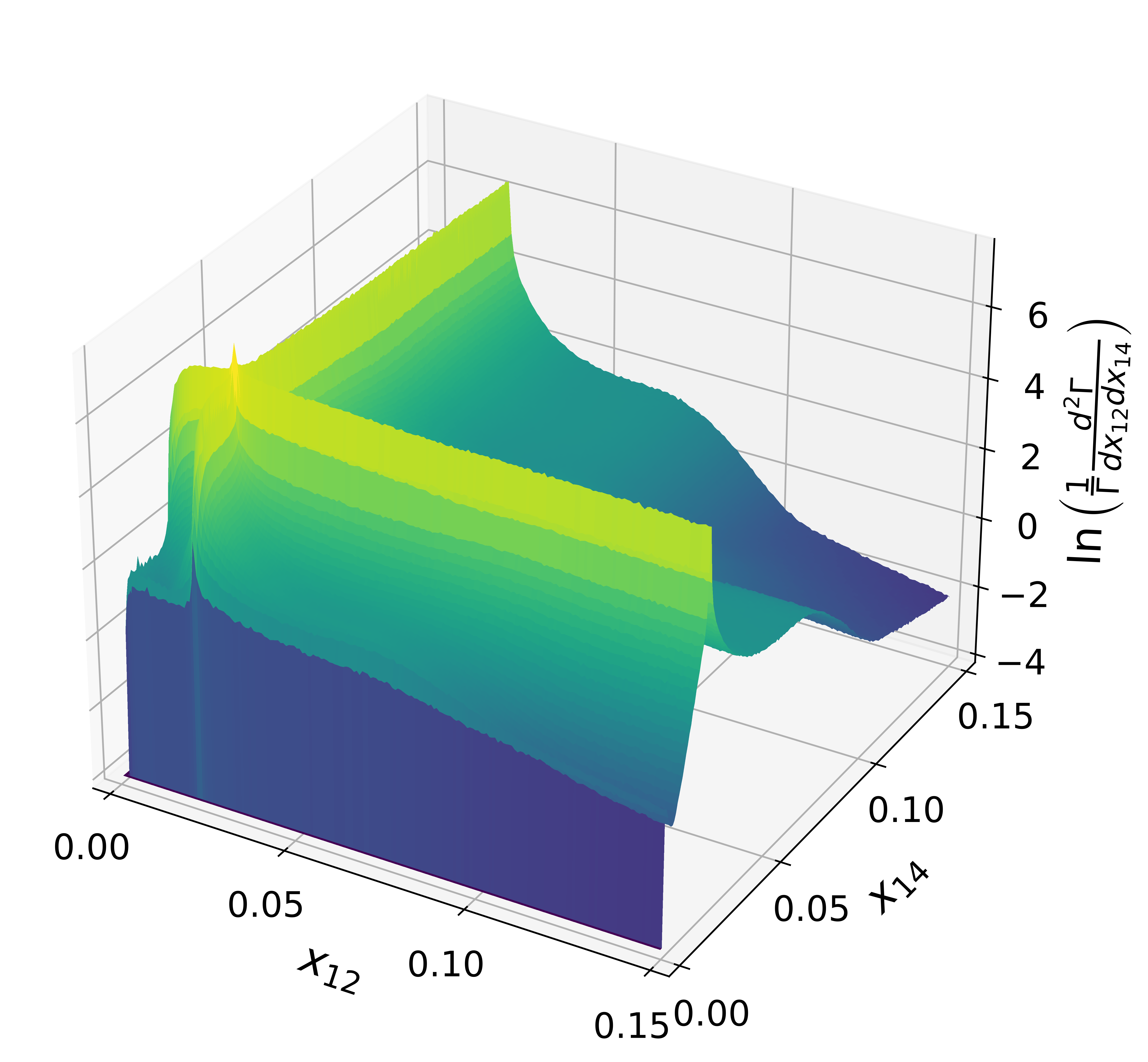}
    \end{minipage}
    \caption{Double differential distribution $\frac{1}{\Gamma}\frac{d^2\Gamma(\Bmmmn)}{dx_{12} dx_{14}}$ calculated with the dispersion approach~\cite{melikhov2000weak} (left) and with the quasi-potential approach~\cite{faustov2022relativistic,galkin2026exclusive} (right) to the relativistic quark model.\label{pic:mmmn_DDD_x12x14}}
\end{figure}

The double differential distribution over $(x_{12}, x_{14})$ for the decay $\Bmmmn$ is presented in Fig.~\ref{pic:mmmn_DDD_x12x14}. It displays the resonant ridge over $x_{12}$ and $x_{14}$ more cleanly. The shelf formed by the excited resonances is also more visible in this distribution. The distribution is symmetric with respect to the diagonal $x_{12} = x_{14}$, which is a direct consequence of the anti-symmetrization of the amplitude.

\begin{figure}[htbp!]
    \begin{minipage}{0.49\textwidth}
        \centering
        \includegraphics[width=1.0\linewidth]{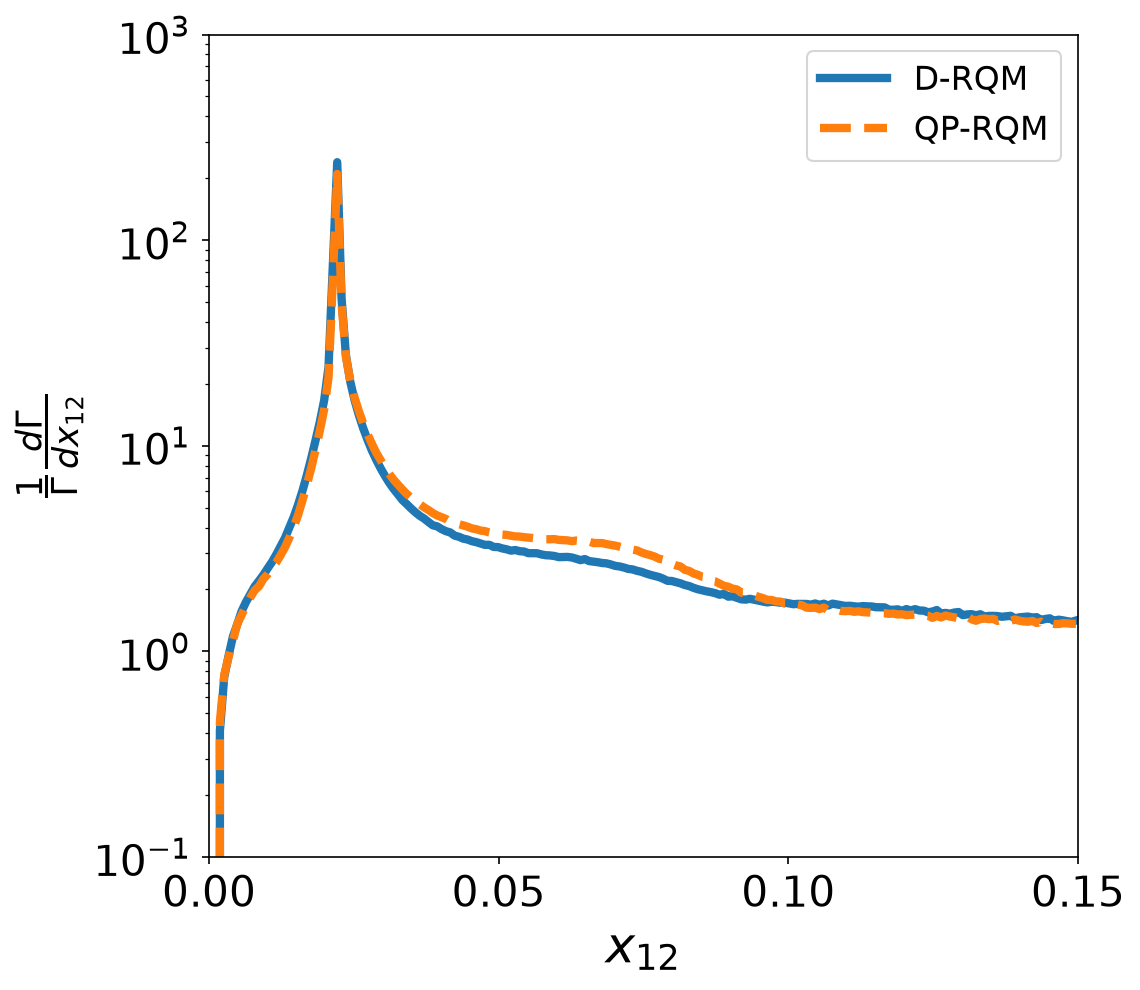}
    \end{minipage}
    \begin{minipage}{0.49\textwidth}
        \centering
        \includegraphics[width=1.0\linewidth]{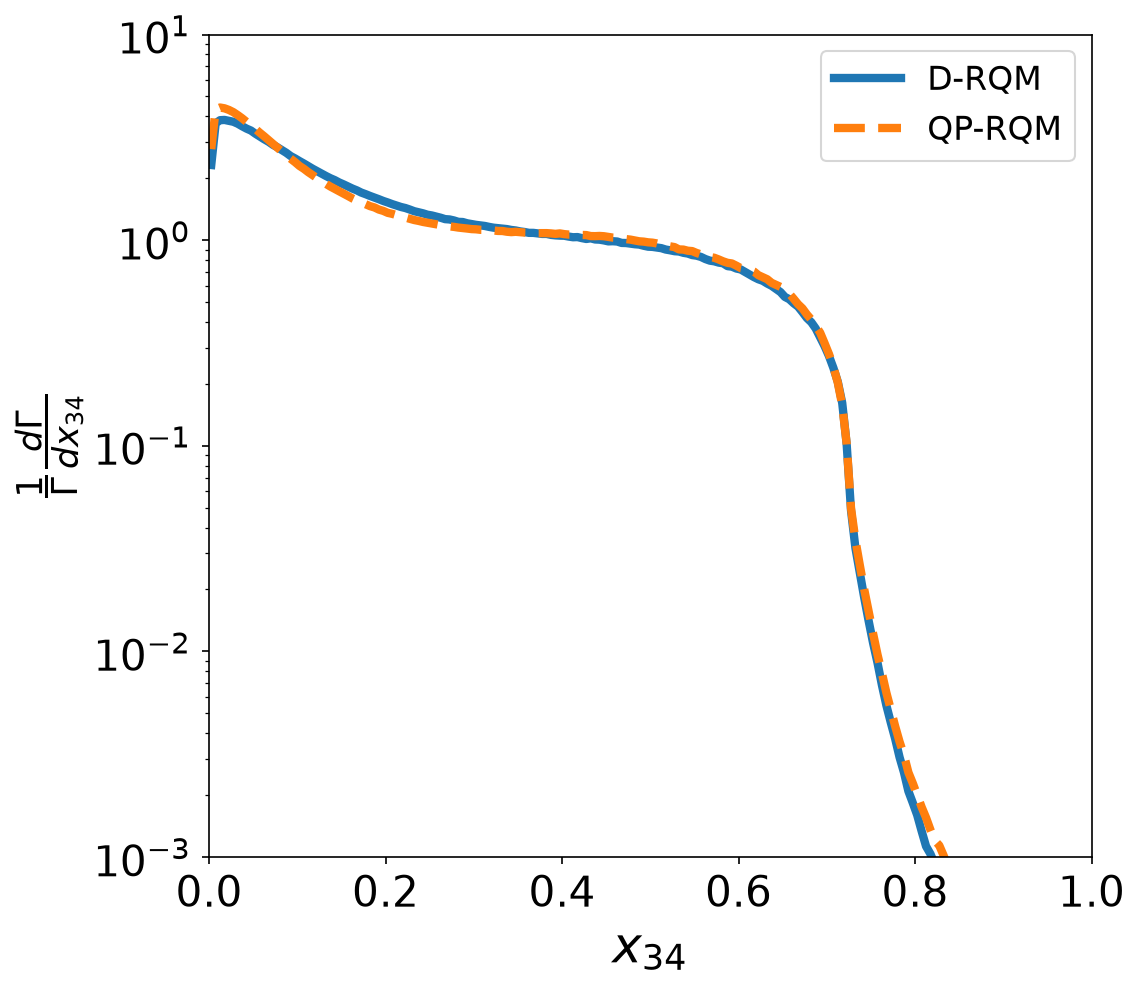}
    \end{minipage}
    \caption{Differential distributions $\frac{1}{\Gamma}\frac{d^2\Gamma(\Bmmmn)}{dx_{12}}$ (left) and $\frac{1}{\Gamma}\frac{d^2\Gamma(\Bmmmn)}{dx_{34}}$ (right).\label{pic:mmmn_SDD_x12_x34}}
\end{figure}

The differential distributions over $x_{12}$ and $x_{34}$ for the decay $\Bmmmn$ are presented in Fig.~\ref{pic:mmmn_SDD_x12_x34}. In the distribution over $x_{12}$, a the narrow $\omega(782)$ peak stands out. The broad peak of the $\rho^0(770)$ resonance is overshadowed by the almost flat conttribution from the $\omega(782)$ peak over the variable $x_{14}$. The shelf formed by the excited resonances is almost invisible. In the distribution over $x_{34}$ a sharp change is still present at $x_{34} \approx 0.73$. It is accompanied by a peak in the low $x_{34}$ region formed by the resonance over $x_{14}$.

\begin{figure}[htbp!]
    \begin{minipage}{0.49\textwidth}
        \centering
        \includegraphics[width=1.0\linewidth]{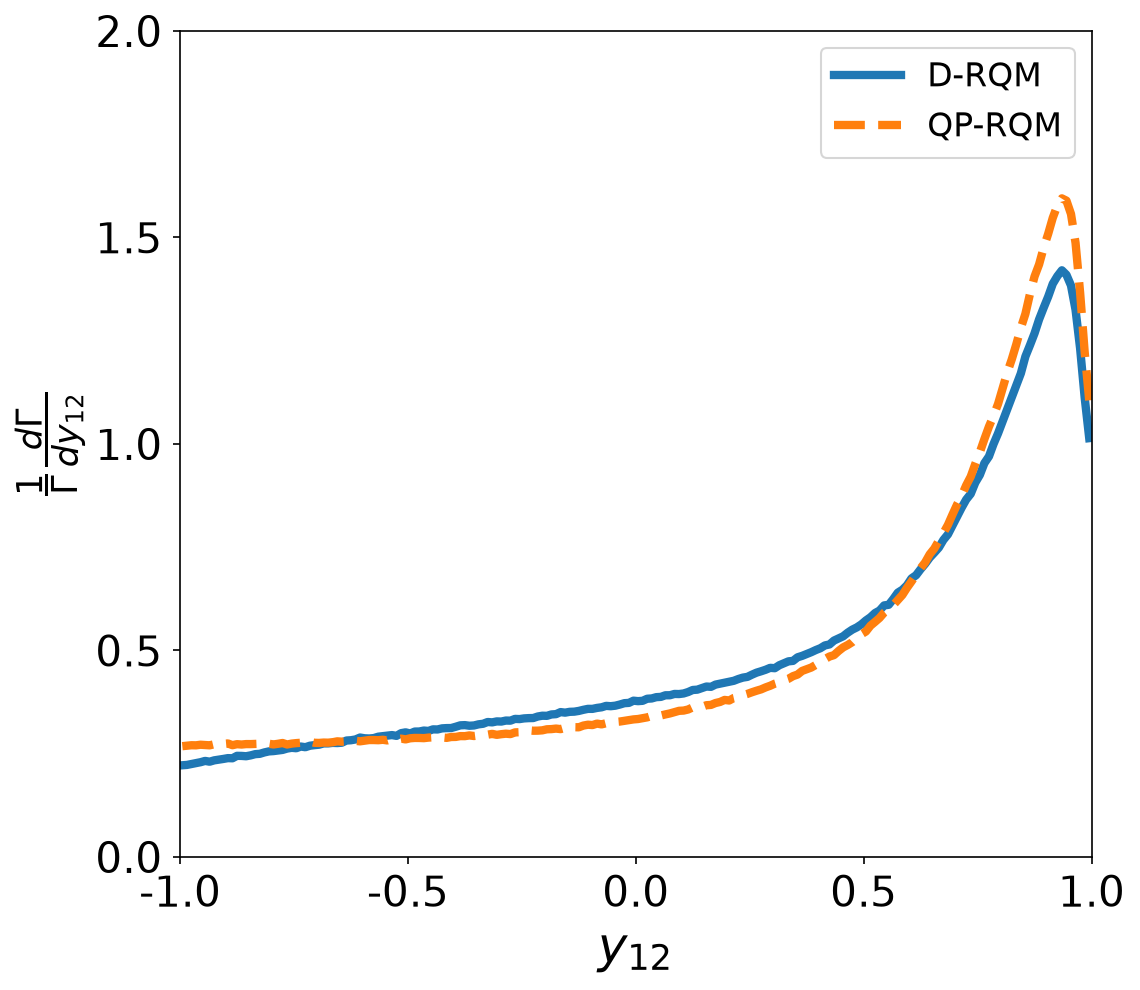}
    \end{minipage}
    \begin{minipage}{0.49\textwidth}
        \centering
        \includegraphics[width=1.0\linewidth]{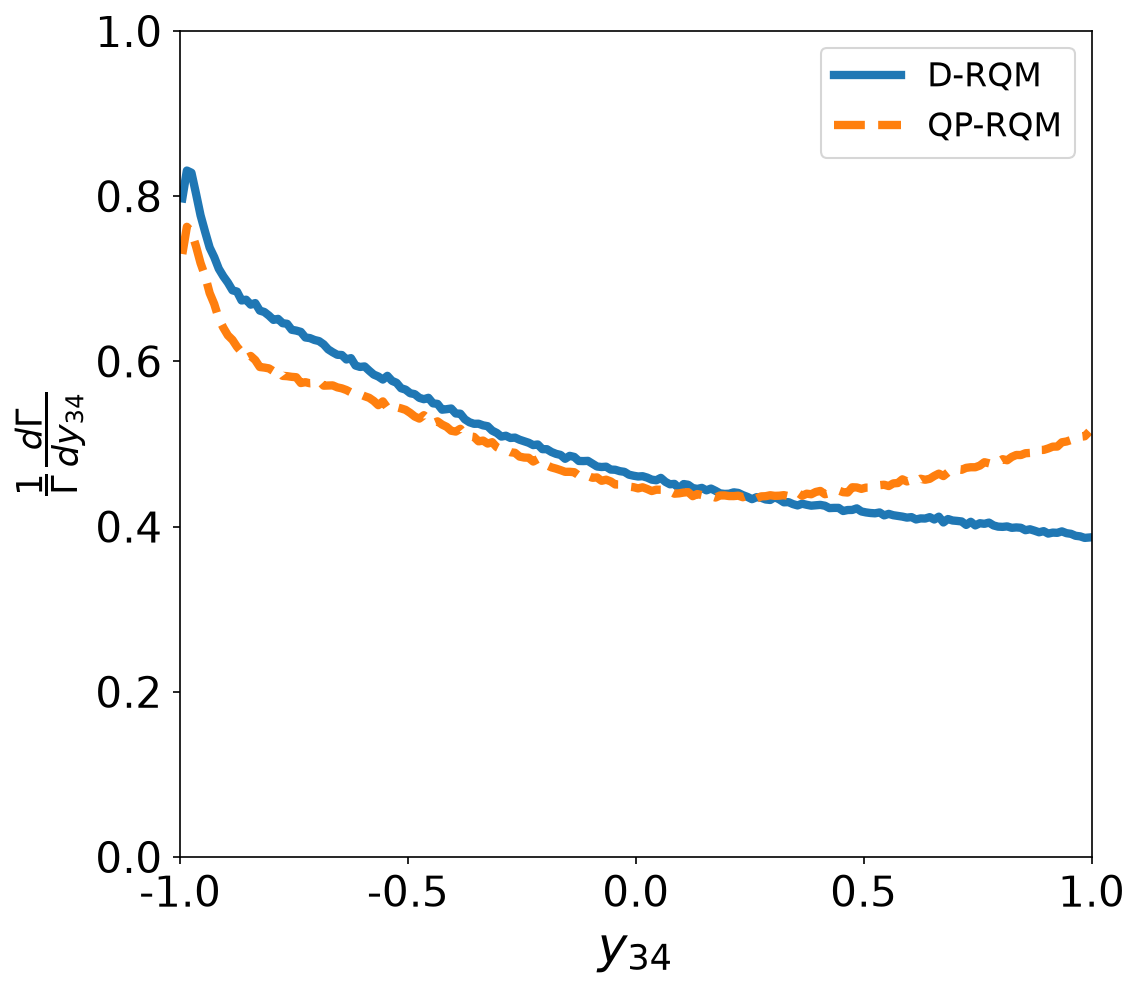}
    \end{minipage}
    \caption{Angular differential distributions $\frac{1}{\Gamma}\frac{d^2\Gamma(\Bmmmn)}{dy_{12}}$ (left) and $\frac{1}{\Gamma}\frac{d^2\Gamma(\Bmmmn)}{dy_{34}}$ (right).\label{pic:mmmn_SDD_theta}}
\end{figure}

The angular differential distributions over $y_{12}$ and $y_{34}$ for the decay $\Bmmmn$ are presented in Fig.~\ref{pic:mmmn_SDD_theta}. While the interference term is relatively small, these distributions differ significantly from the corresponding distributions in Fig.~\ref{pic:mmne_SDD_theta}. The reason for this is the anti-symmetrization of the amplitude. In essence, the distribution over $y_{12}$ with identical leptons consists of three components: the direct term (the distribution over $y_{12}$ in the non-identical lepton case), the exchange term (the distribution over $y_{14}$ in the non-identical lepton case), and the interference term. The second term is the major contributor to the difference between the two distributions. The distribution over $y_{12}$ is close to the result of our earlier work~\cite{danilina2020decays} with a peak at $y_{12} \approx 0.9$, yet the form factor difference is not as pronounced. The distribution over $y_{34}$ differs from our previous result significantly. A peak at $y_{34} \approx -1$ remains, but the limit at $y_{34} \approx 1$ is no longer zero.

\begin{figure}[htbp!]
    \begin{minipage}{0.49\textwidth}
        \centering
        \includegraphics[width=1.0\linewidth]{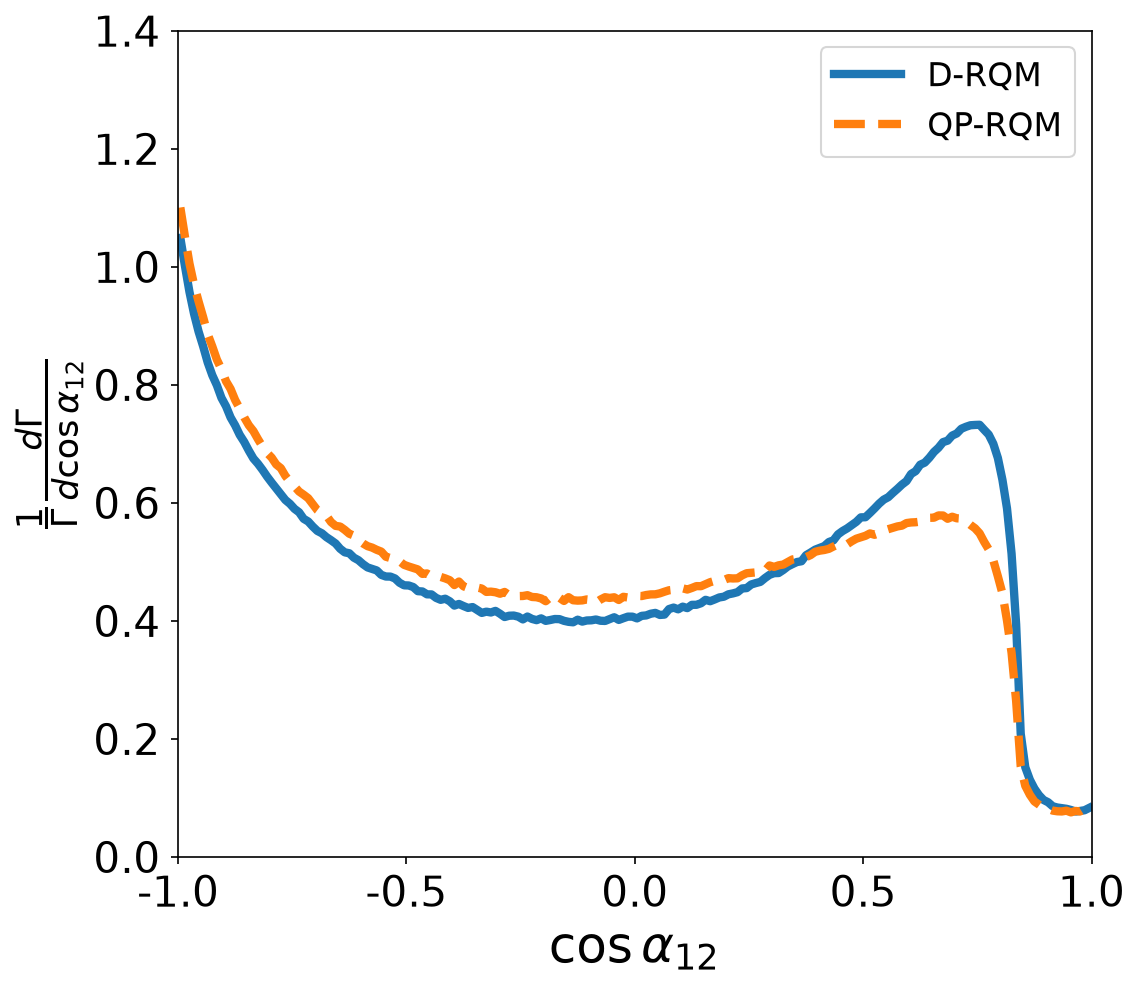}
    \end{minipage}
    \begin{minipage}{0.49\textwidth}
        \centering
        \includegraphics[width=1.0\linewidth]{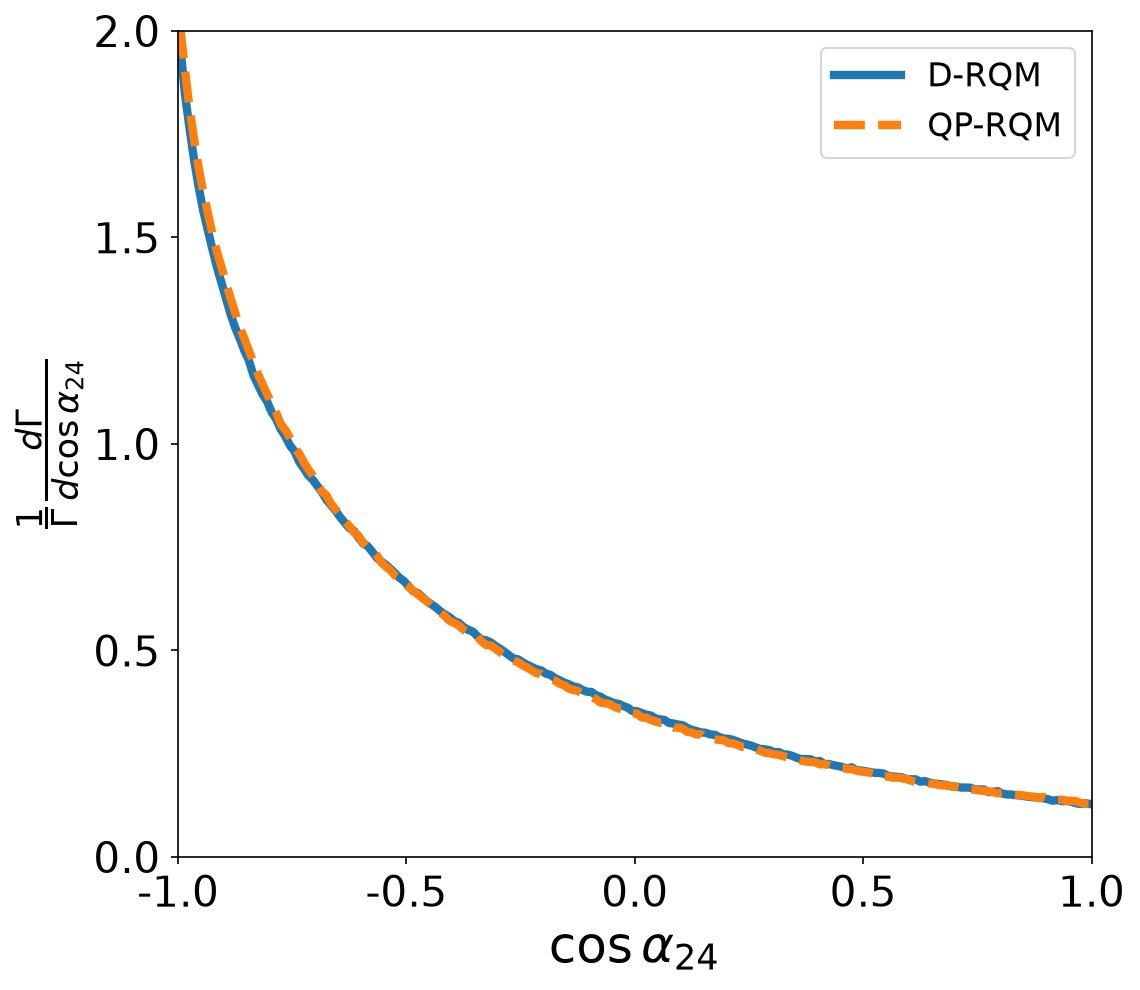}
    \end{minipage}
    \caption{Angular differential distributions $\frac{1}{\Gamma}\frac{d^2\Gamma(\Bmmmn)}{d\cos{\alpha_{12}}}$ (left) and $\frac{1}{\Gamma}\frac{d^2\Gamma(\Bmmmn)}{d\cos{\alpha_{24}}}$ (right).\label{pic:mmmn_SDD_alpha}}
\end{figure}

The angular differential distributions over $\cos \alpha_{12}$ and $\cos \alpha_{24}$ for the decay $\Bmmmn$ are presented in Fig.~\ref{pic:mmmn_SDD_alpha}. The distribution over $\alpha_{12}$ exibits a familiar sharp decline at $\cos \alpha_{12} \approx 0.9$ due to the kinematic restrictions on the dominant $\omega(782)$ resonance, similar to Fig.~\ref{pic:mmne_SDD_alpha}. In addition, a peak appears at $\cos \alpha_{12} = -1$. This is a consequence of the anti-symmetrization of the amplitude which leads to the distributions over $\cos \alpha_{12}$ and $\cos \alpha_{14}$ being identical. The distribution over $\cos \alpha_{24}$ is similar to Fig.~\ref{pic:mmne_SDD_alpha} in consequence to the interference term being small.

\begin{figure}[htbp!]
    \begin{minipage}{0.32\textwidth}
        \centering
        \includegraphics[width=1.0\linewidth]{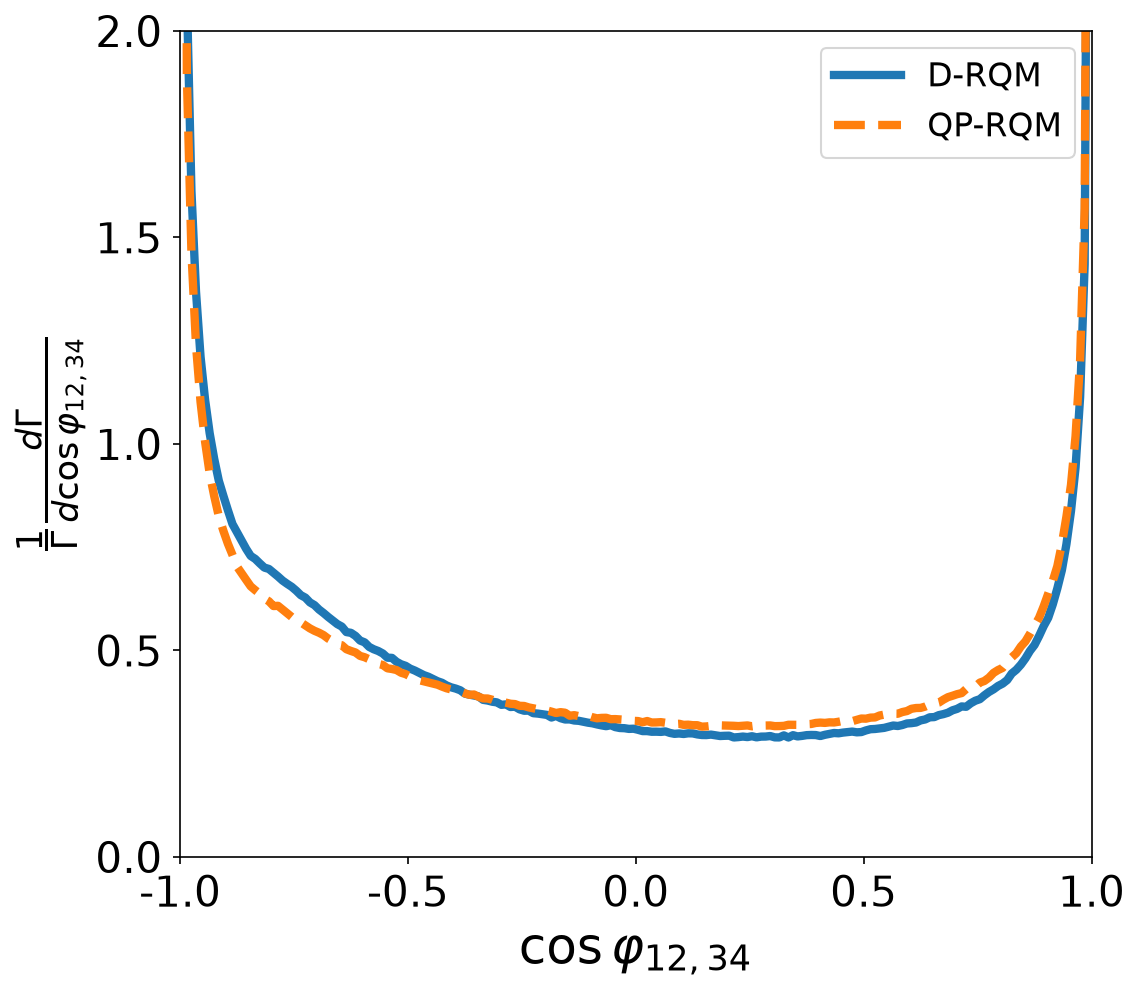}
    \end{minipage}
    \begin{minipage}{0.32\textwidth}
        \centering
        \includegraphics[width=1.0\linewidth]{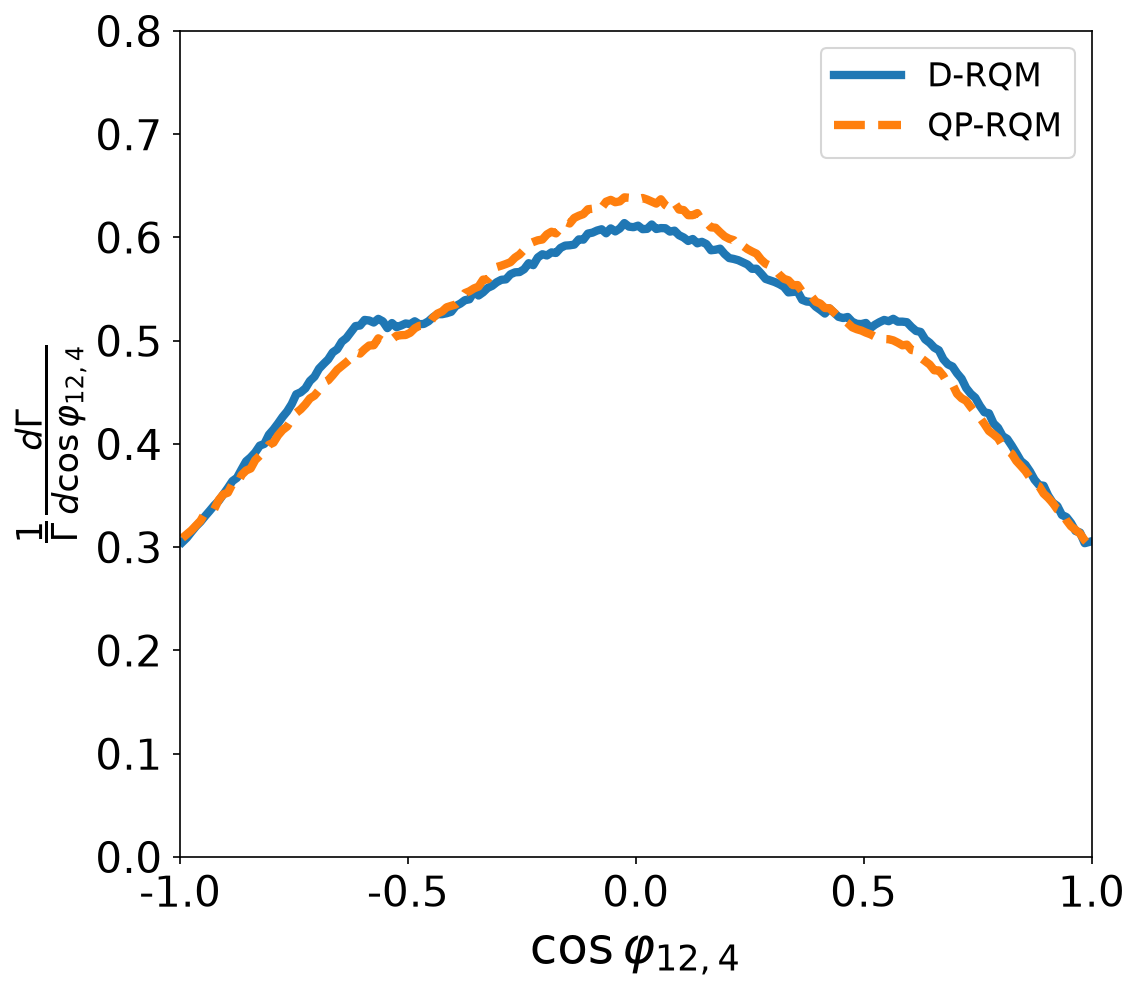}
    \end{minipage}
    \begin{minipage}{0.32\textwidth}
        \centering
        \includegraphics[width=1.0\linewidth]{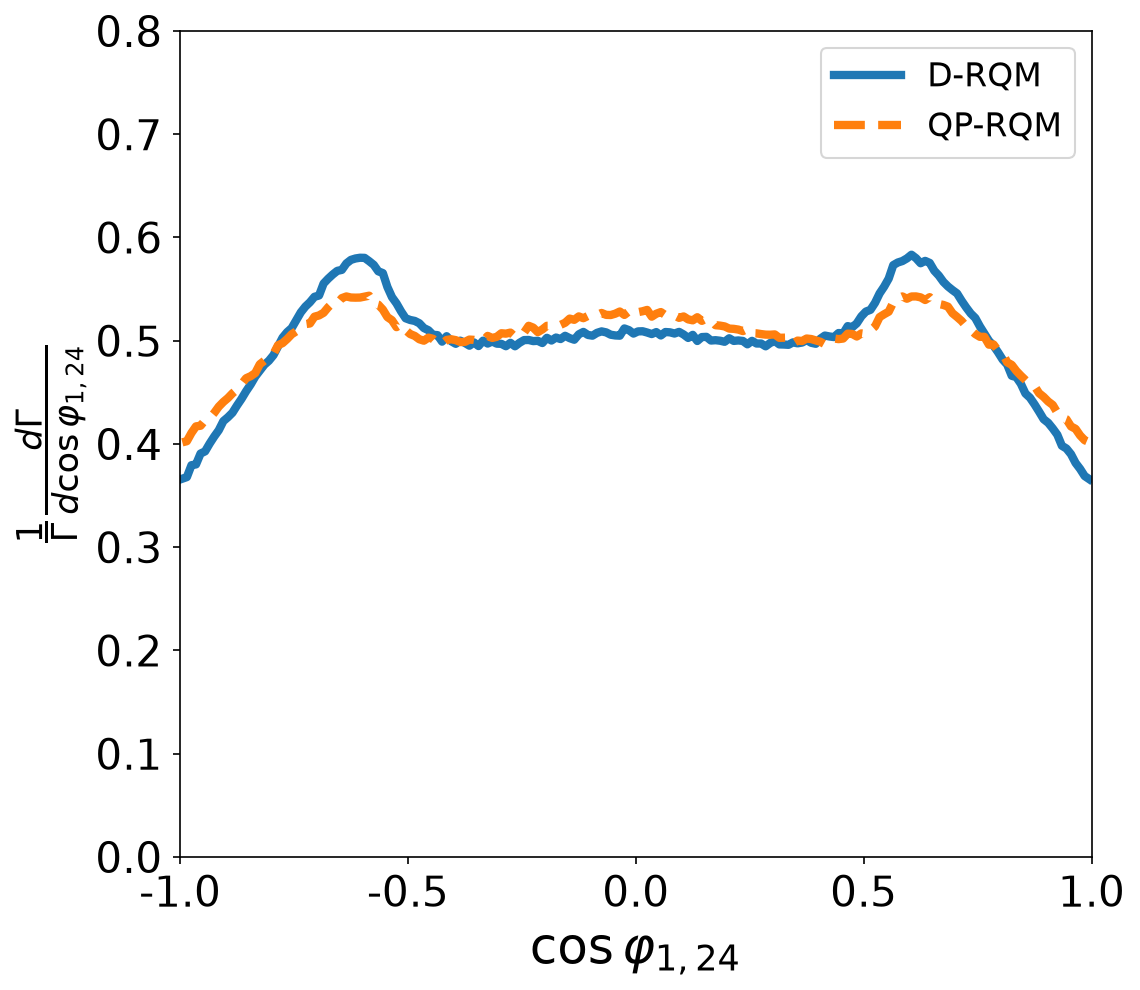}
    \end{minipage}
    \caption{Angular differential distributions $\frac{1}{\Gamma}\frac{d^2\Gamma(\Bmmmn)}{d\cos{\varphi_{12,34}}}$ (left), $\frac{1}{\Gamma}\frac{d^2\Gamma(\Bmmmn)}{d\cos{\varphi_{12,4}}}$ (center), and $\frac{1}{\Gamma}\frac{d^2\Gamma(\Bmmmn)}{d\cos{\varphi_{1,24}}}$ (right).\label{pic:mmmn_SDD_phi}}
\end{figure}

The angular differential distributions over $\cos \varphi_{12,34}$, $\cos \varphi_{12,4}$, and $\cos \varphi_{1,24}$ for the decay $\Bmmmn$ are presented in Fig.~\ref{pic:mmmn_SDD_phi}. The distribution over $\cos \varphi_{12,34}$ is asymmetric, while the other two distributions still retain the symmetry. In comparison to the non-identical lepton case (Fig.~\ref{pic:mmne_SDD_phi}), a slight increase is visible in the negative values of $\cos \varphi_{12,34}$. The distribution is considerably different from the corresponding distribution over $\cos \varphi$ obtained in Ref.~\cite{danilina2020decays}. In the distribution over $\cos \varphi_{12,4}$, a broad peak at $\cos \varphi_{12,4} = 0$ is accompanied by a pair of the 'cat ears'. The distribution over $\cos \varphi_{1,24}$ is identical to Fig.~\ref{pic:mmne_SDD_phi}. 

For all cases we set the natural integration limits for the dimensionless invariant masses. Our predictions for the branching ratios of the decays are presented in Table~\ref{tab:branching_ratios}. The results obtained with the form factors calculated with two different quark models are in satisfactory agreement with each other. Both models yield similar behavior in the distributions with the main difference being in the absolute values of the branching ratios. As the quark models are based on completely different approaches, the difference in the absolute values of the branching ratios can be considered an estimate of the theoretical uncertainty from the non-perturbative effects. Our results show that this uncertainty is about 30\%. 

The interference term between the direct and exchange amplitudes in the case with identical leptons in the final state was estimated to be positive and considerably smaller than the branching ratio itself in~\cite{danilina2020decays}. The precise calculation of the interference term in the present work confirms this estimate. The interference term constitutes about 1\% of the total branching ratio and is positive in both $\Bmmmn$ and $\Beeen$ decays.

\begin{table}[htbp!]
\caption{\label{tab:branching_ratios} Branching ratios for the decays $\Bllin$ and $\Bllln$.}
\begin{ruledtabular}
\begin{tabular}{c|c|c|c|c}
& $\Bmmne$ & $\Beemn$ & $\Bmmmn$ & $\Beeen$ \\
\hline
D-RQM & $3.99\times 10^{-8}$ & $4.13\times 10^{-8}$ & $4.01\times 10^{-8}$ & $4.18\times 10^{-8}$ \\
QP-RQM & $3.01\times 10^{-8}$ & $3.15\times 10^{-8}$ & $3.02\times 10^{-8}$ & $3.16\times 10^{-8}$ \\
\end{tabular}
\end{ruledtabular}
\end{table}

\section{Summary}

In the present work, we have revisited the rare four-leptonic decays $\Bllin$ and $\Bllln$. Compared to our previous works, we have introduced several improvements to the calculations.
\begin{enumerate}
    \item[1.] The relative phase of the excited vector resonances with respect to the light ones was adjusted.
    \item[2.] The difference between the results obtained with two different quark models for the form factors was investigated.
    \item[3.] The method of Orthogonal Amplitudes was applied to the case of identical leptons in the final state, allowing for a precise calculation of the interference term between the direct and exchange amplitudes. 
    \item[4.] Non-zero lepton masses, precise bremsstrahlung formula, subtraction procedure and excited resonances were included in the calculations in the case of identical leptons in the final state.
\end{enumerate}

Considering these improvements, we have obtained the branching ratios for the decays $\Bllin$ and $\Bllln$ within two different quark models for the form factors. The results are presented in Table~\ref{tab:branching_ratios}. The difference between the results obtained with the two quark models can be considered an estimate of the theoretical uncertainty from the non-perturbative effects, which is about 30\%. Furthermore, we have calculated a number of differential distributions over invariant masses and angular variables, and double differential distributions for the decays $\Bmmne$ and $\Bmmmn$. They are presented in the Figures~\ref{pic:mmne_DDD_x12x34}--\ref{pic:mmmn_SDD_phi}. The use of different form factor models allowed us to investigate the effect of them on the distributions. The results show that the angular distributions are highly dependent on the form factor model used in the calculations, while the invariant mass distributions are less affected. This somewhat limits the potential of using the angular distributions in search for new physics. 

\begin{acknowledgments}
This work was funded by the Russian Science Foundation (RSF), grant No. 25-22-00614 (Rare 4-lepton decays of heavy mesons with the method of orthogonal amplitudes), https://rscf.en/project/25-22-00614
\end{acknowledgments}


\bibliography{bib.bib}

@article{danilina2018four,
  title={Four-leptonic decays of charged and neutral B mesons within the standard model},
  author={Danilina, AV and Nikitin, NV},
  journal={Physics of Atomic Nuclei},
  volume={81},
  number={3},
  pages={347--359},
  year={2018},
  publisher={Springer}
}

@article{aaij2019search,
  title={Search for the rare decay ${{{B}^+}} \rightarrow {\mu^+} {\mu^-} {\mu^+} {\nu_\mu}$},
  author={Aaij, R. and Beteta, {C. Abellán} and Adeva, B. and Adinolfi, M. and Aidala, C.A. and Ajaltouni, Z. and Akar, S. and Albicocco, P. and Albrecht, J. and Alessio, F. and others},
  journal={The European Physical Journal C},
  volume={79},
  number={8},
  year={2019},
  pages={675},
  hyphenation = {english}
}

@article{danilina2020decays,
  title = {Decays of charged ${B}$ mesons into three charged leptons and a neutrino},
  author = {Danilina, A. and Nikitin, N. and Toms, K.},
  journal = {Phys. Rev. D},
  volume = {101},
  issue = {9},
  pages = {096007},
  numpages = {14},
  year = {2020},
  hyphenation = {english}
}

@article{ivanov2022analysis,
  title = {Theoretical analysis of the leptonic decays ${B}\rightarrow\ell\ell\ell'\overline{\nu}_{\ell'}$},
  author = {Ivanov, {Mikhail A.} and Melikhov, Dmitri},
  journal = {Phys. Rev. D},
  volume = {105},
  issue = {1},
  pages = {014028},
  numpages = {12},
  year = {2022},
  month = {Jan},
  hyphenation = {english}
}

@article{ivanov2022ident,
  title = {Theoretical analysis of the leptonic decays ${B}\rightarrow\ell\ell\ell\overline{\nu}_{\ell}$: Identical leptons in the final state},
  author = {Ivanov, {Mikhail A.} and Melikhov, Dmitri},
  journal = {Phys. Rev. D},
  volume = {105},
  issue = {9},
  pages = {094038},
  numpages = {8},
  year = {2022},
  hyphenation = {english}
}

@article{bharucha2021probingstructurebmeson,
  title={Probing the structure of the ${B}$ meson with ${B}\to\ell\ell\ell'\nu$}, 
  author={Bharucha, Aoife and Kindra, Bharti and Mahajan, Namit},
  year={2021},
  eprint={2102.03193},
  archivePrefix={arXiv},
  journal={arXiv},
  primaryClass={hep-ph},
  hyphenation = {english}
}

@article{wang2022qcd,
  title={{QCD} factorization for the four-body leptonic {B}-meson decays},
  author={Wang, Chao and Wang, Yu-Ming and Wei, Yan-Bing},
  journal={Journal of High Energy Physics},
  volume={2022},
  number={2},
  pages={1--54},
  year={2022},
  hyphenation = {english}
}

@article{kurten2023dispersion,
  title = {Dispersion relations for ${B}^-\rightarrow\ell^-\overline{\nu}_{\ell}\ell'^-\ell'^+$ form factors},
  author = {K\"urten, Stephan and Zanke, Marvin and Kubis, Bastian and {van Dyk}, Danny},
  journal = {Phys. Rev. D},
  volume = {107},
  number = {5},
  pages = {053006},
  numpages = {21},
  year = {2023},
  hyphenation = {english}
}

@article{beneke2021qcd,
  title={{QCD} factorization of the four-lepton decay ${B}^-\rightarrow\ell^-\overline{\nu}_{\ell}\ell'^-\ell'^+$},
  author={Beneke, Martin and B{\"o}er, Philipp and Rigatos, Panagiotis and Vos, {K. Keri}},
  journal={The European Physical Journal C},
  volume={81},
  number={7},
  pages={638},
  year={2021},
  hyphenation = {english}
}

@article{baranov1996production,
  title={Production of doubly flavored baryons in pp, ep, and $\gamma$ $\gamma$ collisions},
  author={Baranov, S.P.},
  journal={Phys. Rev. D},
  volume={54},
  number={5},
  pages={3228},
  year={1996},
  hyphenation = {english}
}

@article{baranov1997semiperturbative,
  title={Semiperturbative and nonperturbative production of hadrons with two heavy flavors},
  author={Baranov, S.P.},
  journal={Phys. Rev. D},
  volume={56},
  number={5},
  pages={3046},
  year={1997},
  hyphenation = {english}
}

@article{baranov2003production,
  title={Production of {$\Omega_{scb}$} baryons in $e^-e^+$ collisions},
  author={Baranov, S.P. and Slad, V.L.},
  journal={Physics of Atomic Nuclei},
  volume={66},
  year={2003},
  pages={1730},
  hyphenation = {english}
}

@article{baranov2004production,
  title={Production of thrice charmed {$\Omega_{ccc}$} baryons in $e^-e^+$ annihilation},
  author={Baranov, S.P. and Slad, V.L.},
  journal={Physics of Atomic Nuclei},
  volume={67},
  year={2004},
  pages={808},
  hyphenation = {english}
}

@article{baranov2006production,
  title={Production of {$\Omega_{scb}$} baryons in photon-photon collisions.},
  author={Baranov, S.P. and Slad, V.L.},
  journal={Physics of Atomic Nuclei},
  volume={69},
  year={2006},
  pages={59},
  hyphenation = {english}
}

@article{baranov2007generalization,
  title={Generalization of the method of orthogonal amplitudes and its application to studying the production of {$\Omega_{scc}$} baryons in $e^-e^+$ annihilation},
  author={Baranov, S.P. and Slad, V.L.},
  journal={Physics of Atomic Nuclei},
  volume={70},
  number={12},
  pages={2113--2119},
  year={2007},
  hyphenation = {english}
}

@article{danilina2024rare,
  title={The rare ${D}_s$-Mesons' Decays into Three Charged Leptons and Neutrinos in the Framework of Standard Model},
  author={Danilina, AV and Nikitin, NV},
  journal={Physics of Atomic Nuclei},
  volume={87},
  number={5},
  pages={426--437},
  year={2024}
}

@article{faustov2022relativistic,
  title={Relativistic description of the semileptonic decays of bottom mesons},
  author={Faustov, R.N. and Galkin, V.O. and Kang, Xian-Wei},
  journal={Phys. Rev. D},
  volume={106},
  number={1},
  pages={013004},
  year={2022},
  hyphenation = {english}
}

@article{melikhov2000weak,
  title={Weak form factors for heavy meson decays: an update},
  author={Melikhov, D and Stech, B},
  journal={Physical Review D},
  volume={62},
  number={1},
  pages={014006},
  year={2000},
  publisher={APS},
  hyphenation = {english}
}

@article{Bagdatova2025,
  author    = {Bagdatova, A.G. and Baranov, S.P. and Nikitin, N.V. and Ostapovich, D.S.},
  title     = {${B}^- \to \mu^+\mu^-e^-\bar{\nu}_e$ and ${B}^- \to e^+e^-\mu^-\bar{\nu}_\mu$ Decays: Updated Predictions},
  journal   = {Moscow University Physics Bulletin},
  year      = {2025},
  volume    = {80},
  number    = {Suppl. 2},
  pages     = {S720--S727},
  doi       = {10.3103/S0027134925702522},
  hyphenation = {english}
}

@article{galkin2026exclusive,
  title={Exclusive semileptonic B decays to the ground and excited states of light mesons},
  author={Galkin, VO and Kang, Xian-Wei},
  journal={Physical Review D},
  volume={113},
  number={7},
  pages={073001},
  year={2026},
  publisher={APS}
}

@article{ivanov2022erratum,
  title = {Erratum: Theoretical analysis of the leptonic decays $B\ensuremath{\rightarrow}\ensuremath{\ell}\ensuremath{\ell}{\ensuremath{\ell}}^{\ensuremath{'}}{\overline{\ensuremath{\nu}}}_{{\ensuremath{\ell}}^{\ensuremath{'}}}$ [Phys. Rev. D 105, 014028 (2022)]},
  author = {Ivanov, Mikhail A. and Melikhov, Dmitri},
  journal = {Phys. Rev. D},
  volume = {106},
  issue = {11},
  pages = {119901},
  numpages = {3},
  year = {2022},
  month = {Dec},
  publisher = {American Physical Society},
  doi = {10.1103/PhysRevD.106.119901},
  url = {https://link.aps.org/doi/10.1103/PhysRevD.106.119901}
}




\end{document}